\documentclass[12pt]{article}
\usepackage[utf8]{inputenc}
\usepackage{amsmath,setspace,geometry}
\usepackage{amsthm}
\usepackage{amsfonts}
\usepackage[shortlabels]{enumitem}
\usepackage{rotating}
\usepackage{pdflscape}
\usepackage{graphicx}
\usepackage{bbm}
\usepackage{comment}
\usepackage[table,dvipsnames]{xcolor}
\usepackage{hyperref}
\hypersetup{colorlinks=true, linkcolor= BrickRed, citecolor = BrickRed, filecolor = BrickRed, urlcolor = BrickRed, hypertexnames = true}
\usepackage[]{natbib} 
\bibpunct[:]{(}{)}{,}{a}{}{,}
\usepackage[english]{babel}
\usepackage{float}
\usepackage{caption}
\usepackage{subcaption}
\usepackage{booktabs}
\usepackage{makecell}
\renewcommand\arraystretch{1.3}
\usepackage{pdfpages}
\usepackage{threeparttable}
\usepackage{lscape}
\usepackage{bm}
\usepackage{comment}
\usepackage{xcolor}
\usepackage{CJKutf8}

\title{Quantifying the Cost of Formalization: Evidence from a License Requirement on a Short-Term-Rental Platform}
\author{
Kaede Hanazawa\thanks{Graduate School of Economics, The University of Tokyo}
\and Kan Kuno\thanks{Market Design Center, Department of Economics, The University of Tokyo}
\and Suguru Otani\thanks{Market Design Center, Department of Economics, The University of Tokyo}
\and Atsushi Yamagishi\thanks{Tohoku University and the University of Tokyo}
\and Peter Coles
\and Leilei Shen
}
\date{\today}

\begin{document}
\begin{CJK*}{UTF8}{min}

\maketitle
\vspace{-2\baselineskip}

\begin{abstract}
\singlespacing
\noindent We study how formalization costs select suppliers. Japan's 2018 short-term-rental reform required suppliers to register under a lower-tier Minpaku status with no statutory application fee and a cap of 180 operating nights per year, obtain a more demanding but uncapped hotel license, or cease operating on the platform. We use a listing-level panel from Tokyo to estimate a model of demand, pricing, and legal-status choice. Pre-reform operating histories identify demand and marginal costs, and post-reform choices identify the private economic burden of formalization. In April 2019, 92.1 percent of the estimation cohort were no longer active on the platform. This measure of platform non-participation does not show whether the properties left accommodation supply. Mean annual profit-equivalent formalization costs are US\$31,084 for Minpaku and US\$42,154 for Hotel status, over six times the corresponding mean potential annual profits. In counterfactual simulations, access to Minpaku more than doubles formal participation relative to a hotel-license-only regime. Removing the Minpaku option lowers total surplus by 38.4 percent. With Minpaku still available, removing its night cap raises formalization from 8.7 to 9.9 percent, increases nights supplied by 58.9 percent, and raises total surplus by 31.6 percent. These surplus measures exclude housing, neighborhood, safety, and fiscal effects, and the paper does not assess whether the night cap's benefits justify its costs.
\end{abstract}

\begingroup
\small\singlespacing
\noindent \textit{Disclosure.} Peter Coles and Leilei Shen are employees of Airbnb, Inc. The views expressed are those of the authors and do not necessarily reflect those of Airbnb, Inc.\par
\endgroup

\clearpage

\section{Introduction}

The effective exercise of state capacity requires administrative legibility. Governments must be able to identify economic actors and observe enough of their activity to tax and regulate them. Formalization brings suppliers within the state's fiscal and regulatory reach, enabling taxation, health and safety enforcement, consumer and worker protection, and regulation of externalities \citep{LeeZhang2017,JensenWeigel2026}. It has been viewed as a key factor in economic development and citizens' welfare, especially in developing countries with a large informal sector \citep{AcemogluJohnsonRobinson2005, BoschEtAl2026, FariasHsuRocha2026}. Formalization also arises in advanced economies when new forms of supply grow quickly or previously unregulated activities are brought under licensing regimes. When compliance is costly, fewer suppliers may continue operating in the regulated market. This raises a question about formalization requirements: how large are the private costs of legal continuation?

We study Japan's 2018 short-term-rental (STR) regulation. Previously active suppliers on a major platform could register under a lower-tier status with an annual night cap, obtain a more demanding but uncapped Hotel license, or cease operating on the platform. Before the reform, Japan had limited registration routes suited to short-term rentals, and many listings operated outside the traditional hotel-licensing framework. The reform made a recognized status a condition of continued platform participation. We follow a cohort of Tokyo listings active in at least six months of fiscal year 2017 (April 2017 through March 2018). At a common post-reform snapshot in April 2019, 92.1\% of the formalization-choice estimation cohort were no longer active on the platform. That figure measures platform non-participation. It does not show whether the properties left accommodation supply or moved to other uses. The sharp decline in platform participation is consistent with the interpretation that even a low-fee, simplified registration can impose substantial costs. Our model estimates those costs separately from suppliers' potential operating returns.

The Private Lodging Business Act, commonly known as the Minpaku Law, introduced a registration route beginning in June 2018. Minpaku generally carries no application fee and is subject to basic requirements such as fire-safety measures. It limits operation to 180 nights per year, and local ordinances can impose tighter limits. A Hotel license allows uncapped operation and entails more demanding zoning, building, fire-safety, and administrative requirements. Under the new regime, intermediary platforms were required to display hosts' official Minpaku registration numbers on their listing pages \citep[\mbox{\S4-7}]{minpaku_guidelines}.

Japan's reform offers two empirical advantages for measuring formalization costs. First, official statistics usually do not record suppliers operating outside formal arrangements. This makes it difficult to observe the full group of suppliers who could formalize, including those who ultimately do not participate. Our platform panel lets us follow previously active listings through the reform and use their pre-reform operating histories to estimate their potential returns. Second, the absence of a statutory application fee makes it possible to distinguish statutory fees from the broader private burden of registration. That burden can include building modifications, administrative time, changes in business practices, and access to an eligible property. These requirements serve safety and neighborhood objectives whose benefits our model does not measure. We estimate the private costs of formalization.

We use de-identified listing-level data analyzed under a research agreement within the platform's systems, with only aggregate results reported. The monthly panel covers Tokyo's 23 wards from January 2016 through March 2025. For the main analysis, we follow listings active before the reform and observe whether they are operating as Minpaku or Hotel or are no longer active on the platform at the post-reform snapshot. Their pre-reform histories provide information on prices, bookings, and listing and host characteristics. These histories let us estimate the operating potential of listings regardless of their subsequent platform participation.

To quantify the cost of formalization for short-term rentals, we estimate a structural model combining differentiated demand, listing-level pricing under status-specific capacity constraints, and the choice of legal status. Pre-reform operating histories identify demand and marginal costs. We use the model to estimate the annual operating profit a listing could earn under each status. Observed choices among Minpaku, Hotel, and non-participation then identify the fixed costs that rationalize those choices. The estimates measure comprehensive private burdens in annual-profit-equivalent terms.

We obtain three main results. First, non-participation dominates the estimation cohort's post-reform choices. In April 2019, 92.1\% were no longer active on the platform, 5.5\% operated as Minpaku, and 2.4\% operated under Hotel status. Second, estimated formalization costs are large relative to potential operating returns. Mean annual profit-equivalent costs are US\$31,084 for Minpaku and US\$42,154 for Hotel, compared with mean potential annual profits of US\$4,901 and US\$5,600, respectively. All monetary values are in U.S. dollars unless otherwise noted. Third, formalization need not retain the suppliers with the highest operating potential. Listings selecting a given status tend to have lower estimated costs for that status. However, the correlations between potential profit and the corresponding cost are only $-0.038$ for Minpaku and $0.041$ for Hotel.

The counterfactuals distinguish the lower-tier route from its night cap. Relative to the observed regime, removing Minpaku reduces the formalization rate from 8.7 to 3.8 percent and lowers total surplus by 38.4 percent. Removing the night cap while retaining Minpaku raises formalization from 8.7 to 9.9 percent and increases nights supplied by 58.9 percent and total surplus by 31.6 percent. The Minpaku option primarily expands legal participation, while its night cap chiefly restricts the operating scale of formalized suppliers.

These findings show that a relatively accessible formalization route can involve substantial private costs and can be associated with widespread non-participation. Policy design matters for both who operates legally and how many nights they supply. Our welfare measures exclude housing, neighborhood, safety, and fiscal effects. The analysis does not assess whether the benefits of the reform or the night cap justify their costs.

\paragraph{Related Literature.}

This paper contributes most directly to the literature on firm informality and
formalization. Entry regulation can discourage formal entrepreneurship and
distort aggregate productivity
\citep{djankov2002regulation,klapper2006entry,poschke2010regulation}.
Some studies have constructed baseline experimental samples of incumbent informal firms before registration assistance or regulatory change and followed their subsequent registration and operating outcomes
\citep{deMelEtAl2013,GalianiEtAl2017,BenhassineEtAl2018}, while a more structural strand of literature recovers formal-entry costs from formal--informal sorting \citep{ulyssea2018firms,imbert2026rural}.
We have two key distinctions from the literature. 
First, our data provide rich pre-enforcement records for a fixed cohort of listings active on the platform. Combined with our structural model of formalization decisions, these data allow us to quantify the cost of formalization while avoiding the selection problem created by the endogenous formalization decision.
They also allow us to analyze which listings chose whether to formalize, illuminating the selection induced by the formalization requirement.
Second, we show that creating a nominally intermediate legal status need not create an economically intermediate path to formality.\footnote{
In a different but related context, \cite{AlvarezPessoaSouza2022} analyzes how the creation of the ``simplified tax system" affects firms' formalization decisions in Brazil.
}
The Minpaku notification was designed as a less stringent alternative to traditional Hotel status, with no statutory application fee and generally lighter formal requirements. Its estimated mean profit-equivalent cost is about 74\% of the corresponding cost for Hotel status. This implies that formalization could create a large private barrier for suppliers beyond the statutory application fee.

The paper also contributes to the recent and growing strand of literature on short-term-rental regulation 
\citep{bibler2025short,jin2024effects,gauss2024regulating,duso2024airbnb,
GuhaEtAl2026}.\footnote{
Broader works on the impact of short-term-rental platforms analyze housing and property markets
\citep{horn2017home,garcia2020short,barron2021effect,koster2021short},
competition with hotels and welfare
\citep{zervas2017rise,farronato2022welfare,li2019competitive}, and platform
search and pricing \citep{fradkin2017search,huang2024pricing}.}
To our knowledge, we are the first to use a model to quantify the private fixed cost of formalization under an STR mandate and to examine the resulting selection among incumbent suppliers. Relative to this literature, our distinctive contribution is to study a mandatory transition into legal status among suppliers observed active before enforcement.

More broadly, this paper contributes to empirical IO research that uses firms'
entry and exit choices to recover fixed and sunk costs and quantify how
regulation reshapes market structure \citep{ryan2012costs,suzuki2013land}.
Most closely, \citet{suzuki2013land} estimates a dynamic entry--exit model of
the Texas lodging industry and shows that land-use regulation raises hotels'
operating and sunk entry costs. We study a different context: the cost of
formalization for suppliers already active on a platform before a registration requirement took effect.
Another relation to the IO literature is the license requirement's two-tier
design: the STR regulation is easier but subject to a night cap, while the traditional hotel license is costlier but free of such a night cap. This connects the paper to work on simplified formal regimes and
size-dependent regulation
\citep{garicano2016firm,harju2019compliance,AlvarezPessoaSouza2022}.
Overall, relative to the IO entry
literature, the key distinction of our paper is to quantify formalization itself as a barrier
to continued participation in an emerging STR market.

\section{Background}
In this section, we present a brief overview of the formalization and regulation of Japan's short-term-rental market, together with the institutional details governing suppliers' legal-status choices.

\subsection{2018 Minpaku Law}

The Private Lodging Business Act, commonly known as the Minpaku Law, came into effect on June 15, 2018. Before the reform, many short-term-rental listings operated outside the traditional hotel-licensing framework. In designated Economic Special Zones, such as parts of Ota Ward in Tokyo, hosts certified under the special-zone private lodging system (\textit{tokku minpaku}) could operate without a hotel license.

The law introduced a nationwide Minpaku registration route. It requires compliance with basic standards for fire safety, guest records, and hygiene, and limits operation to 180 nights per year. The government's enforcement guidelines require intermediary platforms to display information about the legal basis for each listing, including the notification number for properties registered under Minpaku \citep[\mbox{\S4-7}]{minpaku_guidelines}.

\begin{figure}[!ht]
  \begin{center}
      \includegraphics[width=\textwidth]{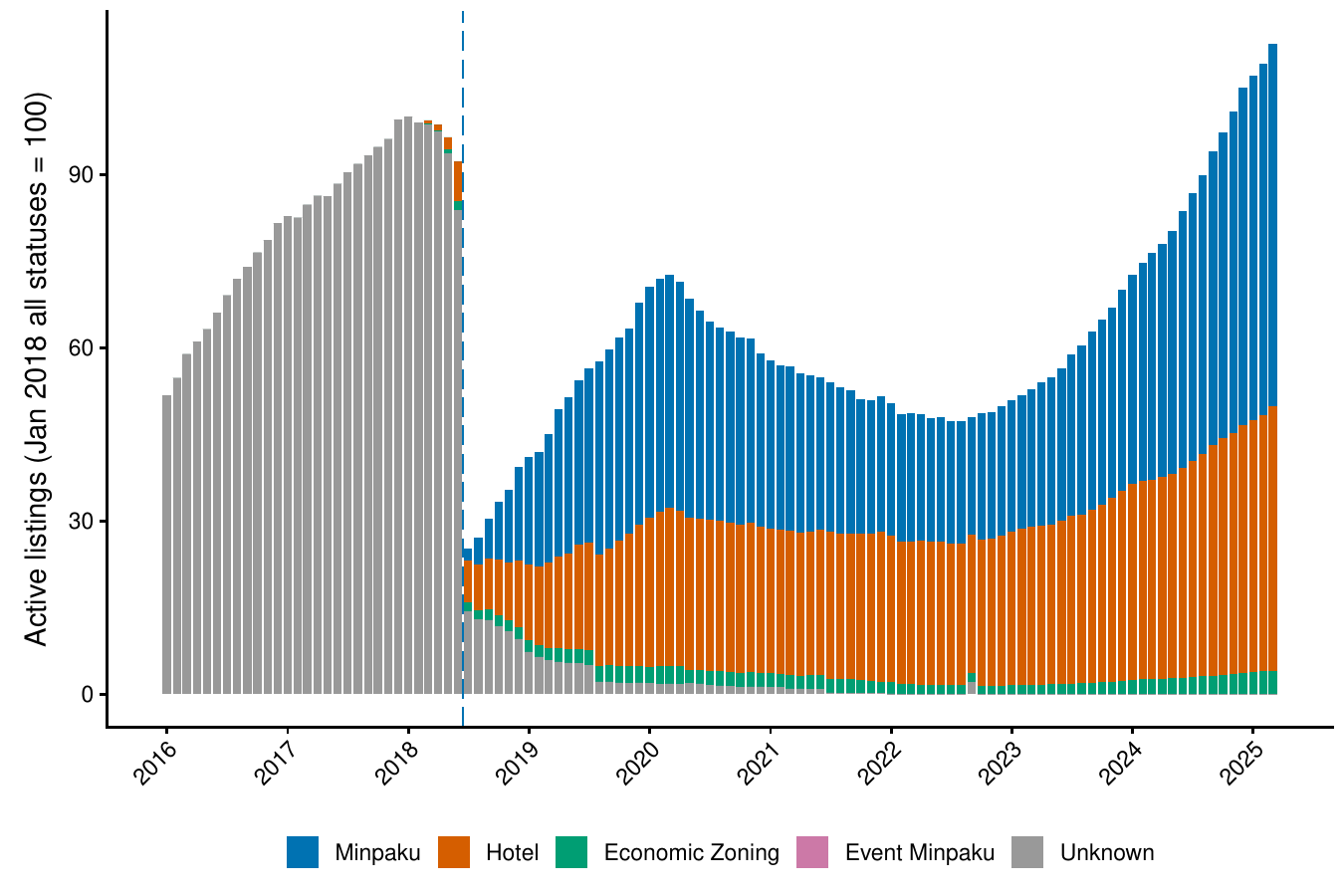}
      \caption{Monthly Platform Listings in Tokyo by Operating Status}
      \label{fg:listing_month_operation_type_count}
  \end{center}
  \footnotesize Notes: The stacked bars report active Tokyo listings by recorded operating status from January 2016 through March 2025. Each segment is expressed relative to the total across all statuses in January 2018, which is set to 100. The dashed vertical line marks the June 2018 enforcement of the Minpaku Law. Economic Zoning denotes listings operating under the special-zone framework in Ota Ward, Event Minpaku denotes temporary lodging approved for specific events, and Unknown denotes active listings whose operating status is missing in the data extract.
\end{figure}

Figure~\ref{fg:listing_month_operation_type_count} shows how the volume and composition of active platform listings in Tokyo changed over time. Listings grew through early 2018. In June 2018, listings without the required registration or license information were deactivated for new bookings \citep{airbnb_japan_deactivation}. This change makes it possible to identify the pre-reform cohort and follow its subsequent activity on the platform. The post-reform snapshot measures non-participation on the platform and leaves the properties' subsequent uses open.

\begin{figure}[h]
  \begin{center}
  \includegraphics[width=\textwidth]{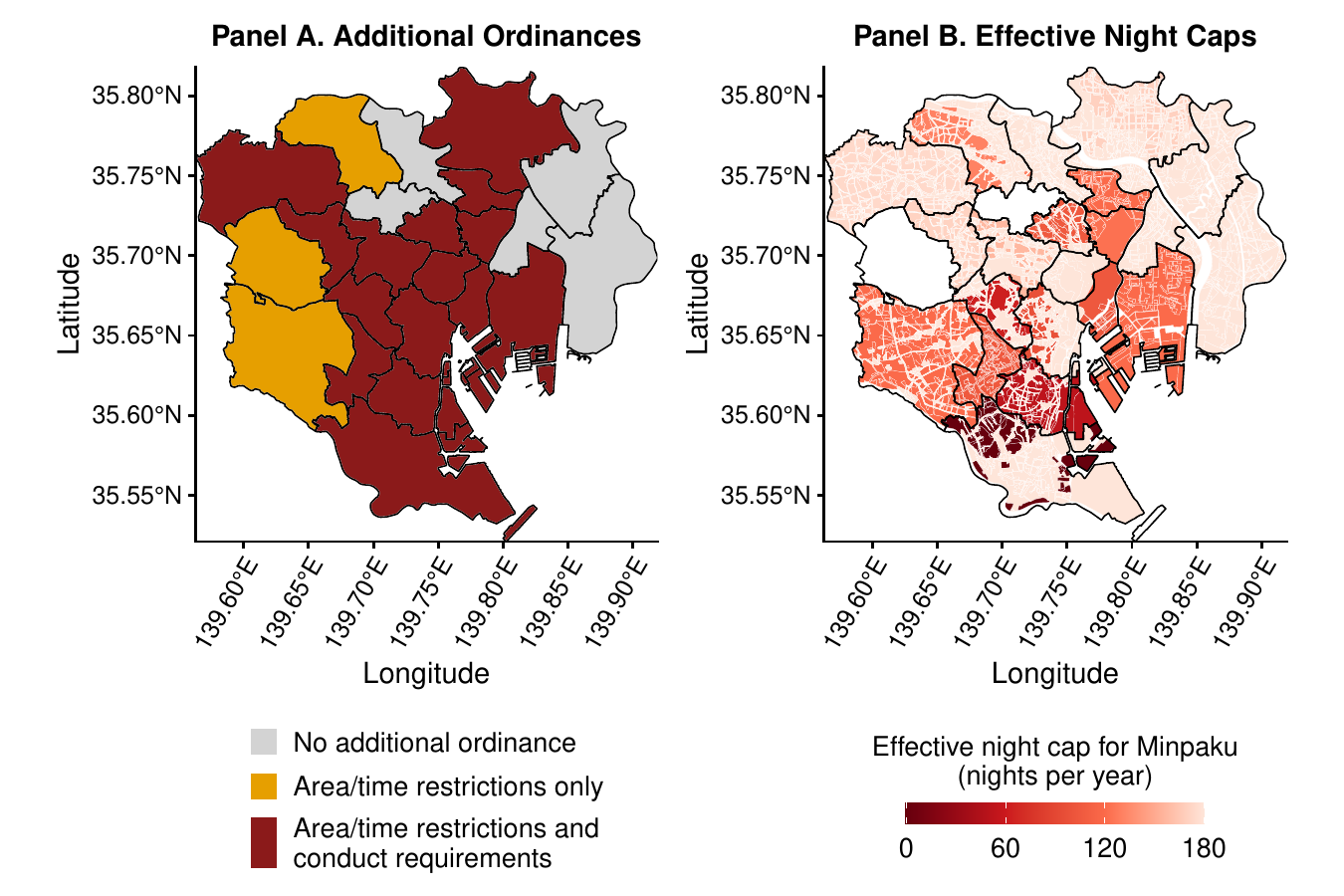}
  \caption{Regulatory Heterogeneity across Tokyo's 23 Wards}
  \label{fg:tokyo_zoning_map} 
  \end{center}
  \footnotesize Notes: Panel A distinguishes wards with no additional ordinance, wards with area or time restrictions only, and wards combining area or time restrictions with conduct requirements. No ward imposes conduct requirements alone. In Panel B, Toshima and Suginami wards (white regions) do not provide land-use-zone data.
\end{figure}

\paragraph{Local operating restrictions.}
Panel A of Figure~\ref{fg:tokyo_zoning_map} classifies Tokyo's 23 wards by the types of add-on ordinances adopted under the Minpaku Law. Eighteen wards adopted an add-on ordinance: 15 combined area or time restrictions with conduct requirements, while three imposed area or time restrictions only. The remaining five wards enacted no additional ordinance.\footnote{The specifics of this regulatory heterogeneity are detailed in Table~\ref{tab:minpaku_regs_part1} and Table~\ref{tab:minpaku_regs_part2} in Appendix~\ref{sec:institutional_details}, which outline the supplementary restrictions each ward implemented beyond the nationwide 180-day annual cap.} Panel B maps the effective annual Minpaku capacity implied by the national cap and local area- and time-specific restrictions at the detailed land-use-zone level as of June 15, 2018. These effective limits range from zero to 180 nights and vary both across wards and within some wards. The Minpaku option is therefore not a uniform 180-night regime: a listing's location determines both the operating constraints and compliance requirements it faces. This institutional heterogeneity generates spatial variation in the incentives and burdens associated with formalization. We exploit this variation in our empirical analysis to quantify barriers to formalization.

\subsection{Post-Reform Legal-Status Options}
If a host wished to continue operating after the introduction of the Minpaku Law, they were required to obtain either Minpaku registration or a hotel license, unless they already held a hotel license. Table~\ref{tab:hotel_minpaku_comparison} summarizes the main costs and benefits for hosts under the Minpaku Law and traditional hotel regulations. Generally, obtaining Minpaku registration is easier and less burdensome, whereas hotels are not subject to a night cap.

\begin{table}[htbp]
\centering
\caption{Comparison of Short-Term Rental Legal Categories in Japan}
\label{tab:hotel_minpaku_comparison}
\resizebox{\textwidth}{!}{\begin{tabular}{p{4.7cm} p{4.7cm} p{4.7cm}}
\toprule
 &
\makecell[c]{Hotels and Inns} &
\makecell[c]{Minpaku} \\
\midrule
Legal Basis
  & Hotel Business Act
  & Private Lodging Business Act \\
Application Fee
  & About 22,000 yen
  & Free \\
Building Use Change
  & Required (unless lodging area <200 m$^2$)
  & Not required; residential use maintained \\
Structural Requirements
  & Fire safety partitions and emergency lighting for certain buildings (e.g., three-story houses, small units)
  & Similar requirements, with exemptions for small, owner-occupied properties. \\
Operating Days
  & No restriction
  & Within 180 days per year \\
Emergency Response
  & On-site response within ~10 minutes required
  & Response within ~30 minutes required \\
Zoning Restrictions
  & Not permitted in residential-only zones
  & Permitted in residential zones \\
Front Desk Requirement
  & Not required (may be imposed by local ordinance)
  & Not required \\
Guest Register Obligation
  & Required
  & Required \\
Measures for Neighbor Relations
  & None
  & Required (must explain to guests and respond to local residents' complaints) \\
\bottomrule
\end{tabular}
 }
\par\smallskip
\begin{minipage}{\linewidth}\footnotesize
Notes: Owner-occupied Minpaku properties with total guest sleeping area of 50 square meters or less qualify for exemptions from emergency lighting and fire separation requirements \citep{jta_minpaku_host_safety}.
\end{minipage}
\end{table}

\paragraph{Costs of switching to Hotel Business status.}
For a new host, submitting a Minpaku notification carries no statutory application fee. Minpaku generally imposes less stringent structural and fire-safety requirements than Hotel status and permits continued residential use. It does not, however, eliminate physical compliance costs: depending on the building's layout, size, and operating arrangement, hosts may still need emergency lighting, alarm systems, evacuation signage, fire separation, or other modifications. In contrast, acquiring a hotel or inn license under the Hotel Business Act requires an application fee of about 22,000 yen and may entail filing a building use-change confirmation under the Building Standards Act, unless the lodging area is less than 200 square meters.
Additional requirements for hotels/inns include installing fire-safety partitions and emergency lighting for certain buildings, such as three-story houses with guest rooms on upper floors, and mandatory emergency lighting/firefighting equipment for small units under 50 square meters. Local authorities often require hotel operators to be able to respond on-site within 10 minutes, compared to 30 minutes for Minpaku. Some areas may impose extra front-desk or monitoring obligations. Lastly, obtaining a hotel license is not possible in residential-only zones where hotel use is prohibited by local ordinances.

\paragraph{Benefits of switching to Hotel Business status.}
The primary benefit of obtaining a hotel or inn license is the removal of the 180-day annual operating limit imposed by the Minpaku Law. Licensed inns may therefore operate year-round, which can substantially raise utilization rates in high-demand areas and offset the modest application and retrofitting costs. Operators are also exempt from the Minpaku regime's bimonthly activity reports and from the requirement to display an exterior Minpaku signboard. In short, while the switch to a hotel license requires upfront investment in regulatory compliance, the unrestricted operating days and lighter ongoing reporting obligations offer strong economic incentives for high-occupancy hosts to formalize their business under the Hotel Business Act.

\section{Data and Descriptive Evidence}

In this section, we describe data and its key features to motivate our model of formalization cost in Section~\ref{sec:model_choice}.

\subsection{Data Sources} 

We use de-identified listing-level data from a major short-term-rental platform, covering Tokyo's 23 wards monthly from January 2016 through March 2025. Airbnb hashed the listing and host identifiers and excluded hosts who opted out of research. The panel contains booking activity and listing and host characteristics. We classify each listing's operating status using the legal basis information hosts provided when listing their property.

The data allow us to follow listings active before the reform and distinguish those later observed as Minpaku, Hotel, active with missing recorded status, or no longer active on the platform.

We supplement the platform panel with two government sources. The Japan Tourism Agency's Accommodation Survey reports lodging activity, and the 2016 Economic Census for Business Activity reports the spatial distribution of accommodation-industry employment. In Section~\ref{sec:estimation}, we explain how these sources enter the empirical implementation.

\subsection{Descriptive Evidence on Formalization}\label{sec:descriptive_evidence}
Table~\ref{tab:listing_month_descriptive_statistics} summarizes operating activity and listing characteristics in the active listing-month panel. Activity is dispersed. The 25th percentile of monthly nights stayed is zero and the 75th percentile is 22 nights. Entire homes or apartments represent 74\% of listings, and the median listing accommodates four guests.

\begin{table}[!ht]
\centering
\caption{Summary Statistics at Listing-Month Level}
\label{tab:listing_month_descriptive_statistics}
\begin{tabular}{lrrrrr}
\toprule
Characteristic & Mean & SD & P25 & Median & P75 \\
\midrule
Monthly nights stayed & 11.6 & 13.4 & 0.0 & 9.0 & 22.0 \\
Average daily rate (USD) & 58.6 & 78.3 & 0.0 & 37.1 & 86.0 \\
Occupancy rate (\%) & 38.0 & 44.1 & 0.0 & 29.0 & 71.0 \\
Guest capacity & 4.3 & 3.0 & 2.0 & 4.0 & 6.0 \\
Number of beds & 2.7 & 2.4 & 1.0 & 2.0 & 3.0 \\
Cumulative number of ratings & 29.8 & 47.5 & 3.0 & 14.0 & 38.0 \\
Host tenure (years) & 2.7 & 2.2 & 0.9 & 2.0 & 4.0 \\
Room type: Entire home/apt & 74.0 &  &  &  &  \\
Room type: Private room & 20.3 &  &  &  &  \\
Room type: Hotel room & 1.8 &  &  &  &  \\
Room type: Shared room & 3.9 &  &  &  &  \\
\bottomrule
\end{tabular}
\par\smallskip
\begin{minipage}{\linewidth}\footnotesize Notes: Eligible active listing-month observations in Tokyo's 23 wards, excluding Event Minpaku. Numeric rows report finite-value summaries. Room-type rows report percent shares in the Mean column, including missing types. Booking value is used to construct the average nightly price for estimation. Its summary statistics are omitted because the underlying values are confidential.\end{minipage}
\end{table}
 
Table~\ref{tab:municipality_level_airbnb_activity_fy2017} summarizes activity across the wards observed in the last complete fiscal year before the reform. Listings in the median ward averaged 98.8 nights stayed over the fiscal year. The median concentration index, calculated as the sum of squared listing shares of annual nights within a ward, was 0.0030. This is equivalent to roughly 333 listings with equal shares of annual nights.

\begin{table}[!ht]
\centering
\caption{Ward-Level Summary Statistics in Fiscal Year 2017}
\label{tab:municipality_level_airbnb_activity_fy2017}
\begin{tabular}{lrrrrrr}
\toprule
Characteristic & N & Mean & SD & P25 & Median & P75 \\
\midrule
Annual nights stayed per listing & 21.0 & 92.8 & 22.7 & 71.7 & 98.8 & 106.3 \\
Concentration index & 21.0000 & 0.0032 & 0.0023 & 0.0015 & 0.0030 & 0.0041 \\
\bottomrule
\end{tabular}
\par\smallskip
\begin{minipage}{\linewidth}\footnotesize Notes: Observed wards in fiscal year 2017. The concentration index is the sum of squared listing shares of annual nights within each ward. The index is undefined for wards with zero nights. Blank cells denote unavailable statistics.\end{minipage}
\end{table}
 
Table~\ref{tab:pre_reform_characteristics_by_post_reform_status} compares the pre-reform characteristics of listings active on April 1, 2017 by their observed status in April 2019. About 94\% were no longer active on the platform, 3.9\% were observed as Minpaku, and 2.0\% as Hotel. Listings observed under either formal status in April 2019 had higher pre-reform nights stayed, booking-value indices, daily rates, and guest capacity than non-participants. Among formal listings observed in April 2019, listings first observed from July 2018 onward account for 65.3\% of Hotel listings and 69.8\% of Minpaku listings, as reported in Table~\ref{tab:formal_listing_composition_april_2019}.

\begin{figure}[!ht]
  \begin{center}
      \includegraphics[width=0.98\textwidth]{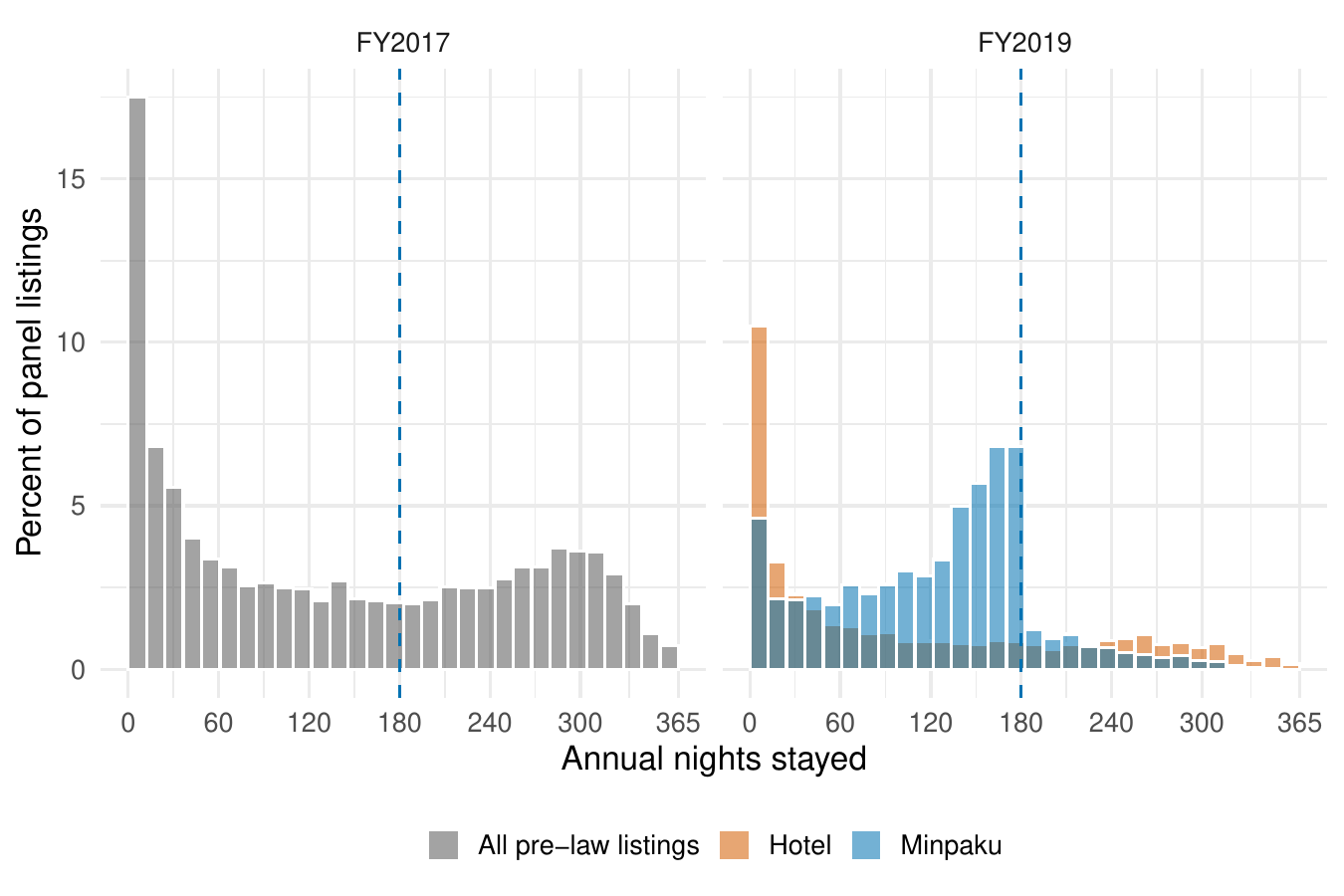}
      \caption{Distribution of Annual Nights Stayed Before and After the Reform}
      \label{fg:annual_nights_stayed_distribution}
  \end{center}
  \footnotesize Notes: The fiscal year 2017 panel includes listings on April 1, 2017, and sums nights stayed from April 2017 through March 2018. The fiscal year 2019 panel includes listings as Minpaku or Hotel on April 1, 2019, and sums nights stayed from April 2019 through March 2020. Bars are percentages of eligible listings within each fiscal-year panel. The dashed line marks the annual Minpaku cap of 180 operating days. Some Minpaku listings show more than 180 nights in FY2019. This is consistent with the data including stays of 30 nights or more, which the platform did not count toward the cap during this period.
\end{figure}

Figure~\ref{fg:annual_nights_stayed_distribution} compares the distribution of annual nights stayed in fiscal years 2017 and 2019. Pre-reform listings operated both below and above 180 nights. In fiscal year 2019, Minpaku activity bunches near the statutory cap and falls sharply beyond it, while Hotel listings are present on both sides of the threshold.

In summary, platform activity was spread across many listings and hosts in each ward, and operating outcomes varied widely across suppliers. Legal continuation among pre-reform listings was rare and positively selected on observed pre-reform activity, while new entrants accounted for most formal listings after the reform. Moreover, realized operating scale overlapped substantially between Minpaku and Hotel listings despite the concentration of Minpaku activity near the 180-night cap. These patterns motivate the model in Section~\ref{sec:model_choice}, in which potential operating returns and heterogeneous, status-specific formalization costs jointly determine legal participation.

\section{Empirical Model}\label{sec:model_choice}

\subsection{Model of host formalization}

Although our model is static, we allow for two regimes, \(t\in\{pre,post\}\). The \(pre\) regime corresponds to the pre-reform period, while the \(post\) regime corresponds to the post-reform period. Let \(m\in\mathcal M\) index a geographic demand market, defined as a Tokyo ward, and let \(z(i)\in\mathcal Z\) denote the aggregated zoning category of host \(i\)'s listing. We refer to \(r(i)=(m(i),z(i))\) as the listing's regulatory location cell. For ward \(m\) and regime \(t\), let \(\mathcal I^t(m)\) denote the set of hosts facing the status choice. Let \(k\in\mathcal K=\{M,H,O\}\) denote the host's legal-status choice, corresponding respectively to Minpaku status, Hotel status, and platform non-participation. Let
\[
\overline{\mathcal I}^{t}(m)
=
\{i\in\mathcal I^t(m): k_i^*\in\{M,H\}\}
\]
denote the set of hosts who operate in regime \(t\) and ward \(m\). Thus, the aggregator and consumer choice set sum over all operating listings in \(\overline{\mathcal I}^{t}(m)\), including listings in different zoning categories within the ward, rather than over all hosts facing the status choice. Let \(j\in\mathcal J^t(m)\) index travelers in market \(m\) and regime \(t\). Denote \(|\mathcal I^t(m)|=N^t(m)\) and \(|\mathcal J^t(m)|=M^t(m)\). We suppress dependence on \(t\) when it is not essential.

\paragraph{Consumer demand.}

Traveler \(j\)'s utility from host \(i\in\overline{\mathcal I}(m)\) is
\[
u_{ij}
=
-\alpha p_i+x_i^{d\prime}\beta+\xi_i+\epsilon_{ij},
\]
where \(p_i\) is the listing price chosen by host \(i\), \(x_i^d\) are observable host characteristics that affect guest utility, and \(\xi_i\) is an unobserved host characteristic. The idiosyncratic taste shock \(\epsilon_{ij}\) is iid Type-I Extreme Value, with scale normalized.

Demand for host \(i\) is therefore
\[
q_i^d(p_i,p_{-i})
=
M(m)
\frac{
\exp(-\alpha p_i+x_i^{d\prime}\beta+\xi_i)
}{
1+\sum_{i'\in\overline{\mathcal I}(m)}
\exp(-\alpha p_{i'}+x_{i'}^{d\prime}\beta+\xi_{i'})
},
\]
where \(p_{-i}\) is the vector of prices chosen by other operating hosts in market \(m\). Define the market share
\[
s_i^d(p_i,p_{-i})=\frac{q_i^d(p_i,p_{-i})}{M(m)}.
\]
The outside share is denoted by \(s_0^d(p_i,p_{-i})\). The standard logit inversion gives
\begin{equation}\label{eq:inversion}
\ln s_i^d(p_i,p_{-i})-\ln s_0^d(p_i,p_{-i})
=
-\alpha p_i+x_i^{d\prime}\beta+\xi_i.
\end{equation}

\paragraph{Host supply conditional on legal status.}

Hosts face a marginal cost of production and a status-specific capacity constraint. Suppose that host \(i\), if operating under legal status \(k\in\{M,H\}\) in market \(m\), has cost function
\begin{equation}\label{eq:cost_function}
C_{i,k}(q_i)
=
\begin{cases}
c_i q_i, & \text{if } q_i\le K_{r(i),k},\\[6pt]
\infty, & \text{if } q_i>K_{r(i),k},
\end{cases}
\end{equation}
where \(m(i)\in\mathcal M\) denotes the demand market in which host \(i\) operates, \(r(i)\) denotes its ward-by-zoning cell, and \(K_{r,k}\) is the capacity constraint imposed on type \(k\) listings in regulatory cell \(r\). We parametrize host \(i\)'s marginal cost as
\begin{equation}\label{eq:marginal_cost}
c_i=x_i^{c\prime}\lambda+\zeta_i,
\end{equation}
where \(x_i^c\) are observable host characteristics that affect marginal cost, and \(\zeta_i\) is an iid unobserved cost component.

We assume that each host is atomistic. Hence the effect of host \(i\)'s own price on the market aggregator
\begin{equation}\label{eq:aggregator}
A(m)
=
1+\sum_{i'\in\overline{\mathcal I}(m)}
\exp(-\alpha p_{i'}+x_{i'}^{d\prime}\beta+\xi_{i'})
\end{equation}
is negligible:
\[
\frac{\partial A(m)}{\partial p_i}\approx 0.
\]
See, for example, \citet{besanko1990logit} and \citet{almagro2025location}. Host \(i\) therefore faces the residual demand curve
\begin{equation}\label{eq:demand_curve}
q_i^r(p_i;A(m))
=
M(m)
\frac{
\exp(-\alpha p_i+x_i^{d\prime}\beta+\xi_i)
}{
A(m)
}.
\end{equation}

Host \(i\)'s operating profit function under legal status \(k\) is
\[
\overline{\pi}_{i,k,m}(p_i;A(m))
=
p_i q_i^r(p_i;A(m))
-
C_{i,k}\!\left(q_i^r(p_i;A(m))\right).
\]
The profit-maximizing price is
\begin{equation}\label{eq:foc_price}
p_{i,k}^*(A(m))
=
\begin{cases}
\displaystyle
c_i+\frac{1}{\alpha},
&
\text{if } q_{i,k}^{u}(A(m))\le K_{r(i),k},
\\[12pt]
\displaystyle
\frac{1}{\alpha}
\left[
\ln M(m)+x_i^{d\prime}\beta+\xi_i-\ln A(m)-\ln K_{r(i),k}
\right],
&
\text{if } q_{i,k}^{u}(A(m))>K_{r(i),k},
\end{cases}
\end{equation}
where
\[
q_{i,k}^{u}(A(m))
=
\frac{M(m)}{A(m)}
\exp\!\left(x_i^{d\prime}\beta+\xi_i-\alpha c_i-1\right)
\]
is the unconstrained quantity evaluated at the unconstrained monopoly price. The corresponding equilibrium quantity is
\begin{equation}\label{eq:foc_quantity}
q_{i,k}^*(A(m))
=
\begin{cases}
\displaystyle
q_{i,k}^{u}(A(m)),
&
\text{if } q_{i,k}^{u}(A(m))\le K_{r(i),k},
\\[8pt]
\displaystyle
K_{r(i),k},
&
\text{if } q_{i,k}^{u}(A(m))>K_{r(i),k}.
\end{cases}
\end{equation}

\paragraph{Host formalization choice.}

The fixed cost of formalization for host \(i\), recognized legal status \(k\in\{M,H\}\), and regulatory cell \(r(i)\) is
\[
e_{i,k,r(i)}
=
\overline e_{i,k,r(i)}-\nu_{i,k}
=
x_i^{e\prime}\gamma_k+\delta_{k,r(i)}-\nu_{i,k},
\]
where \(x_i^e\) are observable host characteristics that affect formalization costs, \(\delta_{k,r(i)}\) is a status-specific ward-by-zoning effect, and \(\nu_{i,k}\) is a status choice shock observed by the host but unobserved by the econometrician.
For \(k\in\{M,H\}\), the sign convention implies that a higher \(\nu_{i,k}\) lowers the realized formalization cost.
We normalize the scale of \(\nu_{i,k}\) to one.

Assuming host \(i\) has perfect foresight over the equilibrium aggregator \(A(m)\), it chooses
\(k\in\{M,H,O\}\) to maximize
\[
\pi_{i,k,m}(A(m))
=
\rho\,
\overline{\pi}_{i,k,m}
\!\left(
p_{i,k}^*(A(m));A(m)
\right)
-
x_i^{e\prime}\gamma_k
-\delta_{k,r(i)}
+
\nu_{i,k}.
\]
The parameter \(\rho\) maps the recovered operating profit under legal status \(k\) into the payoff relevant for the post-reform formalization decision. For example, if \(\overline{\pi}_{i,k,m}\) is measured as a flow profit, then \(\rho\) can be interpreted as an effective discounted duration over which the host capitalizes operating profits when choosing whether and how to participate legally.

We normalize the deterministic value of platform non-participation to zero. Define
\begin{equation}\label{eq:mean_util}
V_{i,k,m}(A(m)\mid\rho,\gamma,\delta)
=
\rho\,
\overline{\pi}_{i,k,m}
\!\left(
p_{i,k}^*(A(m));A(m)
\right)
-
x_i^{e\prime}\gamma_k
-\delta_{k,r(i)},
\end{equation}
with \(V_{i,O,m}(A(m)\mid\rho,\gamma,\delta)=0\).

If \(\{\nu_{i,k}\}_{k\in\mathcal K}\) are iid Type-I Extreme Value with scale normalized to one, then the legal-status-choice probability is
\begin{equation}\label{eq:type_choice_prob}
P_{i,k,m}
\!\left(
\theta^e;A(m),\theta^d,\theta^c
\right)
=
\frac{
\exp\!\left(
V_{i,k,m}(A(m)\mid\rho,\gamma,\delta)
\right)
}{
\sum_{k'\in\mathcal K}
\exp\!\left(
V_{i,k',m}(A(m)\mid\rho,\gamma,\delta)
\right)
},
\end{equation}
where \(\theta^e=(\rho,\gamma,\delta)\), and \(\theta^d,\theta^c\) enter through the recovered operating profit component of \(V_{i,k,m}\).

\paragraph{Equilibrium.}

An equilibrium is a fixed point in the aggregator. In particular:
\begin{enumerate}
\item Given an equilibrium aggregator \(A^*(m)\), each host optimally chooses its legal status \(k_i^*=k_i^*(A^*(m))\), price \(p_{i,k_i^*}^*(A^*(m))\), and quantity \(q_{i,k_i^*}^*(A^*(m))\).
\item The set of operating hosts is
\[
\overline{\mathcal I}(m;A^*(m))
=
\{i\in\mathcal I(m):k_i^*(A^*(m))\in\{M,H\}\}.
\]
Equilibrium prices and legal-status choices are consistent with the aggregator:
\begin{equation}\label{eq:aggregator_fixed_point}
A^*(m)
=
1+
\sum_{i\in\overline{\mathcal I}(m;A^*(m))}
\exp\!\left(
-\alpha p_{i,k_i^*}^*(A^*(m))
+x_i^{d\prime}\beta
+\xi_i
\right).
\end{equation}
\end{enumerate}

\section{Estimation}\label{sec:estimation}
\subsection{Estimation Strategy}
We estimate the model parameters in three steps: demand parameters
\(\theta^d=(\alpha,\beta)\) in the first stage, supply parameters
\(\theta^c=\lambda\) in the second stage, and parameters governing formalization choice
\(\theta^e=(\rho,\gamma,\delta)\) in the third stage. We assume that these
parameters are invariant across the two regimes \(t\in\{pre,post\}\).

Denote the set of hosts who operate in regime \(t\) and market \(m\) by
\[
\overline{\mathcal I}^{t}(m)
=
\{i\in\mathcal I^t(m):k_i^*\in\{M,H\}\}.
\]
We assume that
\[
\overline{\mathcal I}^{pre}(m)\subset \mathcal I^{post}(m).
\]
That is, hosts who operated before the reform remain in the post-reform
potential choice set, although they may choose platform non-participation after the reform.
To avoid the censoring issue induced by the post-reform night-cap constraint,
we use data from hosts \(i\in\overline{\mathcal I}^{pre}(m)\) to estimate
\(\theta^d\) and \(\theta^c\). We then estimate \(\theta^e\) using the
post-reform formalization choices of the same hosts, including platform non-participation.

\paragraph{Demand side.}

From the inversion formula \eqref{eq:inversion}, we obtain
\[
\xi_i
=
\ln s_i^d-\ln s_0^d+\alpha p_i-\beta x_i^d.
\]
Equivalently, since \(s_i^d=q_i^d/M(m)\) and \(s_0^d=q_0^d/M(m)\),
\[
\xi_i
=
\ln q_i^d-\ln q_0^d+\alpha p_i-\beta x_i^d.
\]
We impose the moment condition
\[
\mathbb E\!\left[\xi_i\mid x_i^d,Z_i\right]
=
\mathbb E\!\left[
\ln q_i^d-\ln q_0^d+\alpha p_i-\beta x_i^d
\;\middle|\;
x_i^d,Z_i
\right]
=
0,
\]
for \(i\in\overline{\mathcal I}^{pre}(m)\) and \(m\in\mathcal M\).
Here \(Z_i\) is the excluded instrument constructed from prior-year host
portfolio information in other wards. Although we abstract from
multi-product decision-making, hosts operating multiple listings may
face lower per-night costs. We estimate \((\alpha,\beta)\) by GMM.

\paragraph{Supply side.}

We use the host's pricing first-order condition \eqref{eq:foc_price} to recover
marginal cost. For the observations used in this step, the unconstrained
first-order condition is
\[
p_i
=
c_i+\frac{1}{\alpha}.
\]
Substituting \eqref{eq:marginal_cost} gives
\[
\zeta_i
=
p_i-\frac{1}{\alpha}-\lambda x_i^c.
\]
Since \(\alpha\) is identified from the demand side, we use the moment condition
\[
\mathbb E\!\left[\zeta_i\mid x_i^c,x_i^d\right]
=
\mathbb E\!\left[
p_i-\frac{1}{\alpha}-\lambda x_i^c
\;\middle|\;
x_i^c,x_i^d
\right]
=
0,
\]
for \(i\in\overline{\mathcal I}^{pre}(m)\) and \(m\in\mathcal M\).
We estimate \(\lambda\) by least squares.

\paragraph{Post-reform formalization choice.}

We first recover the post-reform equilibrium aggregator:
\[
A^{post}(m)
=
1+
\sum_{i'\in\overline{\mathcal I}^{post}(m)}
\exp\!\left(
-\alpha p_{i'}
+\beta x_{i'}^d
+\xi_{i'}
\right).
\]
By the logit inversion \eqref{eq:inversion},
\[
\exp\!\left(
-\alpha p_i+\beta x_i^d+\xi_i
\right)
=
\exp(\ln s_i^d-\ln s_0^d)
=
\frac{s_i^d}{s_0^d}
=
\frac{q_i^d}{q_0^d}.
\]
Therefore,
\begin{equation}\label{eq:recover_A_post}
A^{post}(m)
=
1+
\sum_{i'\in\overline{\mathcal I}^{post}(m)}
\frac{q_{i'}^d}{q_0^d}.
\end{equation}
Thus \(A^{post}(m)\) can be computed from observed post-reform quantities and
the outside option.\footnote{Post-reform quantities may be affected by the
night cap, but there is no rationing in the model. When the cap binds, the host
raises price to clear residual demand at the cap, as implied by
\eqref{eq:foc_price} and \eqref{eq:foc_quantity}. Thus the observed quantity is
still demand evaluated at the equilibrium price, so the logit inversion remains
valid. The cap enters when recovering status-specific counterfactual prices,
quantities, and profits; it does not change the construction of
\(A^{post}(m)\) in \eqref{eq:recover_A_post}.}

Given \(A^{post}(m)\), we recover each host's residual demand curve from
\eqref{eq:demand_curve}. Based on the estimated marginal cost \(c_i\), we
recover \(C_{i,k}(q_i)\) and the potential operating profit
\[
\overline{\pi}_{i,k,m}
\!\left(
p_{i,k}^*(A^{post}(m));A^{post}(m)
\right)
\]
for each recognized legal status \(k\in\{M,H\}\). For hosts in
\(\overline{\mathcal I}^{pre}(m)\) who no longer participate on the platform after the reform, this object is the
counterfactual post-reform operating profit they would have obtained under legal status
\(M\) or \(H\).

The deterministic component of host \(i\)'s status-\(k\) payoff is
\[
V_{i,k,m}(A^{post}(m)\mid\rho,\gamma,\delta)
=
\rho\,
\overline{\pi}_{i,k,m}
\!\left(
p_{i,k}^*(A^{post}(m));A^{post}(m)
\right)
-
x_i^{e\prime}\gamma_k
-\delta_{k,r(i)},
\]
with \(V_{i,O,m}(A^{post}(m)\mid\rho,\gamma,\delta)=0\). The Type-I Extreme Value
shock scale is normalized to one. The coefficient \(\rho\) maps recovered
operating profit into the payoff relevant for the post-reform formalization
decision. For example, if \(\overline{\pi}_{i,k,m}\) is measured as flow profit,
then \(\rho\) can be interpreted as an effective discounted duration over which
the host capitalizes operating profits when choosing whether and how to participate legally.

Let \(\mathbb I\{k_{im}=k\}\) be an indicator equal to one if host \(i\) in
market \(m\) chooses legal status \(k\) after the reform. Plugging
\(\widehat A^{post}(m)\), \(\widehat\theta^d\), and \(\widehat\theta^c\) into
the choice probability \eqref{eq:type_choice_prob}, we estimate \(\theta^e\) by
maximizing
\begin{equation}\label{eq:formalization_likelihood}
\log\mathcal L
\!\left(
\theta^e;
\widehat A^{post},
\widehat\theta^d,
\widehat\theta^c
\right)
=
\sum_{m\in\mathcal M}
\sum_{i\in\overline{\mathcal I}^{pre}(m)}
\sum_{k\in\mathcal K}
\mathbb I\{k_{im}=k\}
\log
P_{i,k,m}
\!\left(
\theta^e;
\widehat A^{post}(m),
\widehat\theta^d,
\widehat\theta^c
\right),
\end{equation}
where \(\theta^e=(\rho,\gamma,\delta)\), and the probability inside the likelihood is
the plug-in version of \eqref{eq:type_choice_prob}. The dependence of
\(\mathcal L\) on the observed data is suppressed.

This likelihood is partial because it is evaluated only on hosts
\(i\in\overline{\mathcal I}^{pre}(m)\). The sample restriction does not change
this probability because membership in \(\overline{\mathcal I}^{pre}(m)\) is
determined before the post-reform status choice shocks are realized. It changes
the distribution of observed host characteristics, but not the conditional
distribution of the post-reform legal-status-choice shocks.

Only relative utility scales are identified in a multinomial logit model. We
therefore normalize the scale of the Type-I Extreme Value status choice shocks to
one and estimate the coefficient on recovered operating profit, \(\rho\),
together with the formalization-cost parameters \(\gamma\) and \(\delta\). Under this normalization,
\(\rho\) is identified relative to the formalization-cost coefficients and provides the
conversion from recovered operating profits into the payoff scale of the
post-reform formalization decision.

Inference should account for estimation error in \(\widehat A^{post}(m)\),
\(\widehat\theta^d\), and \(\widehat\theta^c\).
In practice, we obtain standard errors for the parameter estimates by
bootstrapping hosts within each market.

\subsection{Empirical Implementation}

\paragraph{Unit of observation, timing, and market definition.}
The unit of observation is a listing. The pre-reform estimation cohort
\(\overline{\mathcal I}^{pre}\) consists of listings in Tokyo's 23 wards that were
active in at least six months of fiscal year 2017. Demand estimation requires usable prices, quantities,
market shares, instruments, and covariates. The descriptive comparisons in Section~\ref{sec:descriptive_evidence}
use a separate cohort of listings active on April 1, 2017.

We construct demand and supply variables from observations in fiscal year
2017, which runs from April 2017 through March 2018. Annual booked nights
are the total across that fiscal year. Average nightly price is total
booking value divided by total booked nights, in U.S. dollars per booked
night. Time-varying listing and host characteristics are measured at their
last observation in the fiscal year.

We define a market by ward and fiscal year for the construction
of listing and outside shares. Throughout, \emph{market} denotes the
model's estimation unit and carries no competition-law market definition.
Market size \(M(m)\) is the sum of booked platform nights and occupied
hotel room nights outside the platform in that ward and fiscal
year. We allocate occupied hotel room nights in Tokyo, from the
Accommodation Survey, across wards in proportion to their
lodging-sector employment in the 2016 Economic Census. We subtract nights
supplied by platform listings classified as hotels from the allocated hotel
room nights before adding the remainder to total platform nights.

\paragraph{Demand specification.}
The demand controls include beds, guest capacity, host tenure, cumulative
ratings, prior operation in fiscal year 2016,
distance to the nearest railway station, and a shared-room indicator. The
specification also includes additional host characteristics and fixed
effects for ward-by-zoning cells.

We instrument for price with a measure of the host's prior-year
portfolio size in other Tokyo wards. The first stage includes the demand controls and
ward-by-zoning fixed effects.

\paragraph{Marginal cost specification and operating capacities.}
The marginal-cost specification includes the log of the host's current
portfolio size in the listing's ward, beds, guest capacity, host
tenure, cumulative ratings, distance to the
nearest railway station, room and building types, and
ward-by-zoning fixed effects. Private rooms and houses are the
omitted categories. Both the demand and marginal-cost specifications use
additional host-characteristic controls. Summary statistics for
confidential host characteristics are omitted.

We construct Minpaku capacity for each ward-by-zoning cell from
the national 180-night limit and the applicable local ordinances. We use
the general rule for an absent host from June 15, 2018 through June 14,
2019. Complete prohibitions are coded as zero capacity.
Appendix~\ref{sec:institutional_details} describes the regulations and
implied capacities.

\paragraph{Formalization cost specification.}
We measure the post-reform choice of each listing in the pre-reform
estimation cohort at the April 2019 snapshot. An active listing with
recorded Minpaku registration status is classified as Minpaku, and an
active listing with recorded Hotel status is classified as Hotel. A
listing with no active record at the snapshot is classified as platform
non-participation. Active listings with missing recorded status are
excluded. Estimation also requires usable post-reform market inputs,
capacities, and recovered profits.

The formalization-cost covariates \(x_i^e\) include the host's listing
portfolio in the ward, guest capacity, host tenure, cumulative
ratings, an indicator for an entire home or apartment, building type,
and additional host characteristics. The Hotel payoff additionally includes an
indicator for whether the listing held Hotel status before the reform.

We include alternative-specific location effects. For each alternative
and ward-by-zoning cell with at least three observed choices of
that alternative, we estimate a separate location effect. We pool cells
with fewer observed choices by broader zoning category. The Minpaku
effects are pooled separately for residential, commercial, and industrial
zones. The Hotel effects are pooled into residential and nonresidential
zones.
 
\section{Results}
Table~\ref{tab:demand_first_stage} reports the demand, first-stage, and
marginal-cost estimates. The first-stage coefficient on the prior-year
host portfolio measure for other Tokyo wards is \(-3.496\), with a
standard error of \(0.403\). A one-unit increase in the instrument is
associated with a USD~3.50 lower nightly price. The excluded instrument
has a first-stage \(F\)-statistic of 75.1.

The estimated demand coefficient on price is \(-0.0344\), with a standard
error of \(0.0041\), implying a constant markup of about USD~29 per booked
night in the model. Demand increases with guest capacity and decreases
with distance from the nearest station. Shared rooms have lower
estimated demand than other room types, conditional on the included
characteristics.

\begin{table}[!htbp]
\centering
\caption{Demand, first stage, and marginal cost estimates}
\label{tab:demand_first_stage}
\label{tab:marginal_cost}
\begingroup
\small
\renewcommand{\arraystretch}{1.02}
\begin{tabular}{lrrr}
\toprule
 & Demand & First stage & Marginal cost \\
\midrule
Price & $-0.0344^{***}$ &  &  \\
 & (0.0041) &  &  \\
Prior-year host portfolio in other wards &  & $-3.496^{***}$ &  \\
 &  & (0.403) &  \\
Log current host portfolio size &  &  & $0.024$ \\
 &  &  & (0.374) \\
Beds & $0.026^{**}$ & $1.284^{***}$ & $1.240^{***}$ \\
 & (0.011) & (0.262) & (0.263) \\
Guest capacity & $0.478^{***}$ & $13.977^{***}$ & $13.025^{***}$ \\
 & (0.058) & (0.221) & (0.229) \\
Host tenure & $-0.00005$ & $0.00426^{***}$ & $0.00511^{***}$ \\
 & (0.00004) & (0.00113) & (0.00099) \\
Cumulative ratings & $0.020^{***}$ & $-0.004$ & $0.002$ \\
 & (0.000) & (0.012) & (0.012) \\
Distance to station & $-0.260^{***}$ & $-10.334^{***}$ & $-10.012^{***}$ \\
 & (0.080) & (1.907) & (1.903) \\
Shared room & $-2.002^{***}$ & $-40.972^{***}$ & $-30.129^{***}$ \\
 & (0.183) & (2.032) & (2.148) \\
Entire home or apartment &  &  & $17.838^{***}$ \\
 &  &  & (1.195) \\
Apartment or condominium &  &  & $-13.201^{***}$ \\
 &  &  & (1.280) \\
Commercial lodging &  &  & $-4.962^{***}$ \\
 &  &  & (1.869) \\
Other or missing building type &  &  & $-5.055^{*}$ \\
 &  &  & (2.906) \\
\addlinespace
Ward-by-zoning fixed effects & Yes & Yes & Yes \\
Excluded instrument F statistic &  & 75.10 &  \\
Mean recovered marginal cost &  &  & \$51.91 \\
Median recovered marginal cost &  &  & \$39.74 \\
Share below zero &  &  & 12.8\% \\
\bottomrule
\end{tabular}
\endgroup
\par\smallskip
\begin{minipage}{0.88\textwidth}
\footnotesize Notes: The first column reports the instrumental variables demand estimates. The second column reports the first stage for price. The third column reports the marginal cost specification, whose dependent variable is recovered marginal cost in U.S. dollars per booked night. The excluded instrument measures the host's prior-year portfolio size in other Tokyo wards. The marginal-cost control is the log of current host portfolio size within the ward. A dash denotes an omitted or unsupported factor category, not a zero estimate. Private rooms and houses are the omitted categories in the marginal cost specification. Additional host-characteristic controls are included. Conventional standard errors are in parentheses. $^{***}p<0.01$, $^{**}p<0.05$, $^{*}p<0.10$.
\end{minipage}
\end{table}
 
The marginal-cost estimates indicate that an additional guest of capacity
is associated with USD~13.03 higher marginal cost per booked night.
Estimated marginal costs are USD~17.84 higher for entire homes or
apartments and USD~30.13 lower for shared rooms than for private rooms.
Relative to houses, apartments or condominiums have marginal costs
USD~13.20 lower. The estimate on current host portfolio size is
imprecise.

\begin{figure}[!htbp]
\centering
\includegraphics[width=0.88\textwidth]{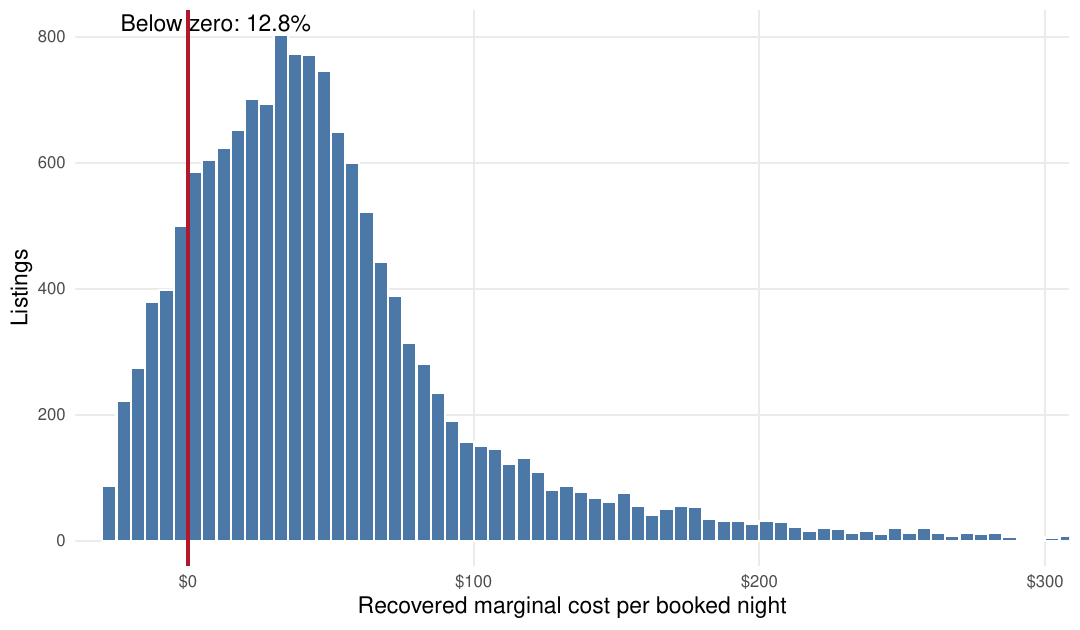}
\caption{Distribution of recovered marginal cost}
\label{fig:marginal_cost_distribution}
\end{figure}

The mean and median recovered marginal costs are USD~51.91 and
USD~39.74 per booked night, respectively. Overall, 12.8 percent of
estimates are below zero, as shown in Figure~\ref{fig:marginal_cost_distribution}.

Table~\ref{tab:entry_cost} reports formalization-cost estimates for
Minpaku and Hotel operation. The coefficient on annual post-reform profit,
\(\rho_\pi\), is \(0.000122\), with a standard error of \(0.000017\).
An additional USD~10,000 in annual profit raises the deterministic
choice index by about 1.22. Dividing a cost coefficient by
\(\widehat{\rho}_\pi\) expresses it in annual profit equivalents.
Conditional on predicted profits and other covariates, greater guest
capacity is associated with lower estimated costs for both statuses.
Listings with existing Hotel status face lower estimated costs of
continuing under that status.

\begin{table}[!htbp]
\centering
\caption{Formalization cost estimates}
\label{tab:entry_cost}
\begin{tabular}{lrr}
\toprule
 & Minpaku & Hotel \\
\midrule
Host listings in market & $0.001$ & $0.013^{*}$ \\
 & (0.003) & (0.008) \\
Guest capacity & $-0.080^{***}$ & $-0.055^{**}$ \\
 & (0.013) & (0.022) \\
Host tenure & $0.000^{***}$ & $0.000$ \\
 & (0.000) & (0.000) \\
Cumulative ratings & $-0.003^{**}$ & $-0.003$ \\
 & (0.001) & (0.002) \\
Entire home or apartment & $0.119$ & $0.450^{**}$ \\
 & (0.121) & (0.183) \\
Apartment or condominium & $0.916^{***}$ & $0.722^{***}$ \\
 & (0.110) & (0.186) \\
Commercial lodging & $0.793^{***}$ & $-0.744^{***}$ \\
 & (0.198) & (0.224) \\
Other or missing building type & $1.274^{***}$ & $-0.154$ \\
 & (0.398) & (0.381) \\
Already had Hotel status &  & $-6.040^{***}$ \\
 &  & (0.408) \\
\addlinespace
Annual profit coefficient $\rho_\pi$ & \multicolumn{2}{c}{$0.000122^{***}$} \\
 & \multicolumn{2}{c}{(0.000017)} \\
\addlinespace
Alternative specific location effects & Yes & Yes \\
Building category omitted & House & House \\
\bottomrule
\end{tabular}
\par\smallskip
\begin{minipage}{0.98\textwidth}
\footnotesize Notes: Positive coefficients raise the formalization cost index. The annual profit coefficient is common across Minpaku and Hotel status. Both specifications include additional host-characteristic controls. Conditional formalization choice stage standard errors are in parentheses. A dash denotes an omitted or unsupported building category, not a zero estimate. $^{***}p<0.01$, $^{**}p<0.05$, $^{*}p<0.10$.
\end{minipage}
\end{table}
 
\begin{samepage}
Table~\ref{tab:entry_fit} compares observed and predicted choices in
the estimation sample. The observed shares are 5.47 percent for Minpaku,
2.39 percent for Hotel, and 92.14 percent for non-participation. Their
predicted shares match at the reported precision, consistent with the
alternative-specific constants in the choice model.
\par\end{samepage}

\begin{table}[!htbp]
\centering
\caption{Observed and predicted legal status choices}
\label{tab:entry_fit}
\begin{tabular}{lrr}
\toprule
Choice & Observed share & Predicted share \\
\midrule
Minpaku & 5.47\% & 5.47\% \\
Hotel & 2.39\% & 2.39\% \\
Non-participation & 92.14\% & 92.14\% \\
\bottomrule
\end{tabular}
\par\smallskip
\begin{minipage}{0.72\textwidth}
\footnotesize Notes: Observed shares use the full formalization-choice estimation sample. Predicted shares are the mean predicted choice probabilities in that same sample.
\end{minipage}
\end{table}
 
\begin{figure}[!htbp]
\centering
\includegraphics[height=0.72\textheight,keepaspectratio]{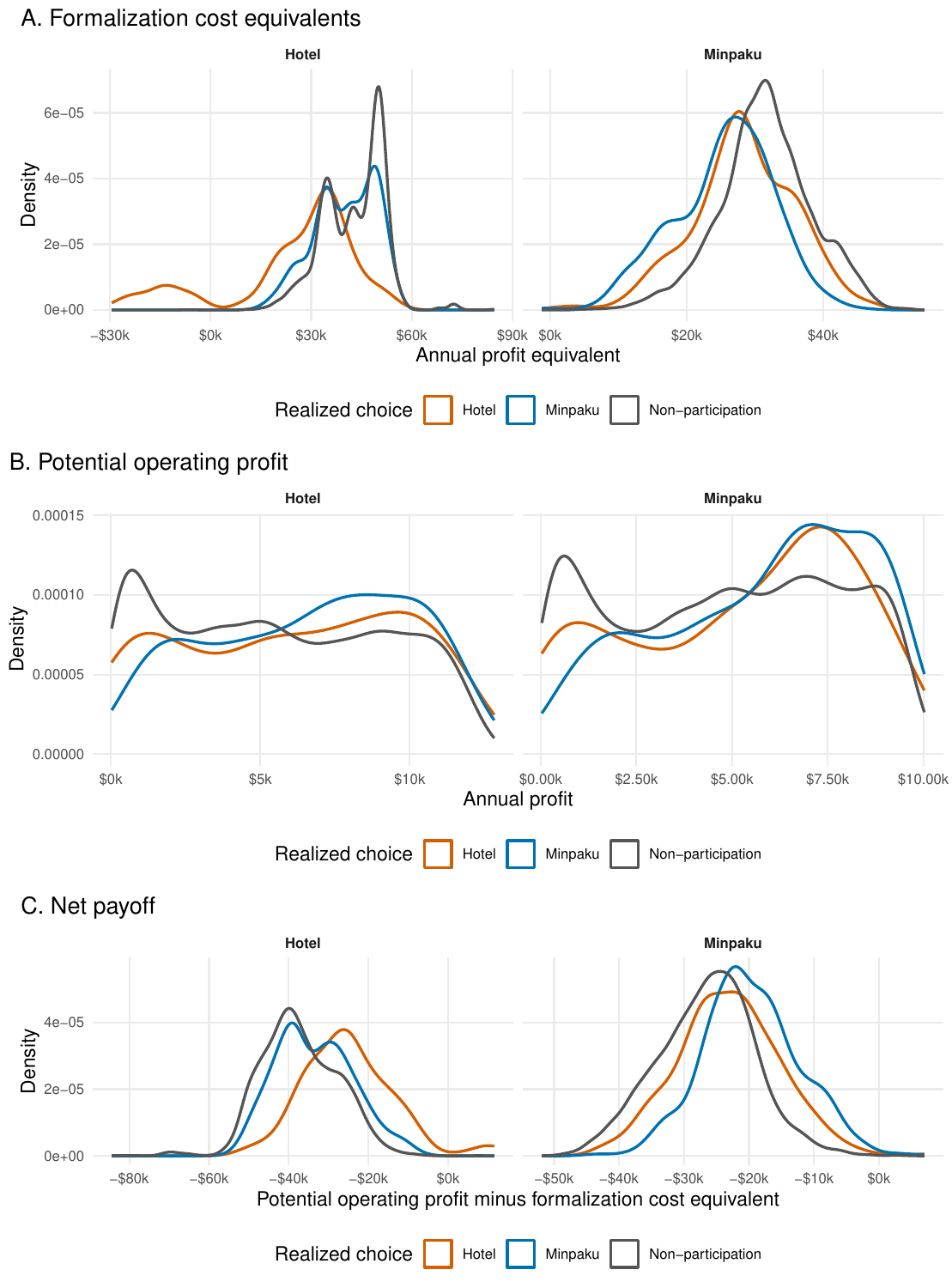}
\caption{Recovered formalization costs, potential operating profits, and net payoffs by realized choice}
\label{fig:entry_distributions}
\begin{minipage}{0.96\textwidth}
\footnotesize Notes: Panel A plots formalization cost equivalents, Panel B
potential annual operating profits, and Panel C net payoffs. Net payoffs
are potential operating profits less the corresponding formalization
cost equivalents. Each panel separates potential Minpaku and Hotel operation.
Curves distinguish the realized April 2019 choice.
\end{minipage}
\end{figure}

Figure~\ref{fig:entry_distributions} and
Table~\ref{tab:recovered_objects} summarize recovered costs, potential
operating profits, and net payoffs. The average annual profit-equivalent
formalization cost is USD~31,084 for Minpaku and USD~42,154 for Hotel.
Mean potential annual operating profits are USD~4,901 for Minpaku and
USD~5,600 for Hotel. Mean net payoffs are USD~\(-26{,}159\) and
USD~\(-36{,}553\), respectively.

For context, a nationwide survey of registered Minpaku properties found
that more than half reported startup expenditures below JPY~3 million
(about US\$27,300) and 65.5 percent reported expenditures below
JPY~5 million (about US\$45,500)
\citep{jta_minpaku_survey_2022}.\footnote{We convert the survey amounts at the
2021 average exchange rate of JPY~109.84 per US\$1
(\href{https://fred.stlouisfed.org/series/AEXJPUS}{Federal Reserve, FRED series AEXJPUS}).
The nationwide online survey was
conducted in November and December 2021 and covered 2,176 registered
properties, or 11.8 percent of all registered properties. Respondents
could select multiple expenditure categories. The percentages measure
how often an expenditure was reported.} The survey measures expenditures
incurred by properties that successfully formalized. Our estimate
captures a broader private burden and can reflect time costs,
administrative effort, uncertainty, and constraints on eligible
properties. Survey respondents reported fire-safety equipment
(79.2 percent), renovations (58.9 percent), and professional assistance
with registration (34.4 percent). These expenditures fund safety and
other measures whose benefits the model does not measure.

We regress centered Minpaku location effects on supplementary ordinance
measures. Table~\ref{tab:ordinance_cost} shows that a one-point increase
in the neighborhood-notification burden score is associated with
USD~2,667 higher estimated annual profit-equivalent formalization cost,
with a standard error of USD~794. The remaining estimates are imprecise
across the 38 location groups. This exercise is descriptive, since
ordinance requirements may be correlated with other local determinants
of formalization. The neighborhood requirements serve objectives whose
benefits the model does not measure.

\begin{table}[!htbp]
\centering
\caption{Ordinance correlates of Minpaku formalization costs}
\label{tab:ordinance_cost}
\begin{tabular}{lr}
\toprule
\multicolumn{2}{c}{Dependent variable: centered Minpaku location} \\
\multicolumn{2}{c}{formalization cost equivalent (USD)} \\
\midrule
Neighborhood notification burden score & $2,667^{***}$ \\
 & (794) \\
Additional documents or confirmations & $293$ \\
 & (3,086) \\
Local signage or display requirement & $-2,197$ \\
 & (3,212) \\
Manager proximity requirement & $6,403$ \\
 & (4,069) \\
\addlinespace
Location groups & 38 \\
$R^2$ & 0.338 \\
\bottomrule
\end{tabular}
\begin{minipage}{0.93\textwidth}
\footnotesize Notes: The table reports one joint OLS regression across identified Minpaku location groups. The dependent variable is the centered estimated Minpaku location formalization cost effect, expressed in U.S. dollars of one-year operating-profit equivalent. The neighborhood-notification burden score ranges from zero to four. The other regressors are listing-weighted location-group exposure measures ranging from zero to one. Conventional standard errors are in parentheses and do not propagate uncertainty from the preceding estimation stages. The associations are descriptive and are not interpreted causally. $^{***}p<0.01$, $^{**}p<0.05$, $^{*}p<0.10$.
\end{minipage}
\end{table}
 
There is substantial heterogeneity in the recovered costs. The
interquartile range is USD~27,079--35,409 for Minpaku and
USD~35,139--49,815 for Hotel. Listings choosing Minpaku have a mean
Minpaku cost of USD~25,446, compared with USD~28,331 for Hotel choosers
and USD~31,490 for non-participants. Hotel choosers have the lowest mean
Hotel cost, at USD~24,518. Estimated Minpaku and Hotel costs have a
correlation of 0.338.

Listings choosing either formal status have higher average potential
profits than non-participants. Potential profit and the corresponding
cost, however, have correlations of only \(-0.038\) for Minpaku and
\(0.041\) for Hotel. The suppliers with the lowest costs of formalization
need not have the highest operating returns.

\begin{table}[!htbp]
\centering
\caption{Recovered profits and formalization cost equivalents}
\label{tab:recovered_objects}
\resizebox{\textwidth}{!}{\begin{tabular}{lrrrr}
\toprule
\multicolumn{5}{l}{\textit{Panel A: Full sample distribution}} \\
Variable & Mean & 25th percentile & Median & 75th percentile \\
\midrule
Minpaku potential operating profit & \$4,901 & \$2,265 & \$5,086 & \$7,402 \\
Hotel potential operating profit & \$5,600 & \$2,265 & \$5,418 & \$8,815 \\
Minpaku formalization cost equivalent & \$31,084 & \$27,079 & \$31,152 & \$35,409 \\
Hotel formalization cost equivalent & \$42,154 & \$35,139 & \$43,503 & \$49,815 \\
Minpaku net payoff & -\$26,159 & -\$31,238 & -\$25,773 & -\$21,174 \\
Hotel net payoff & -\$36,553 & -\$43,613 & -\$37,678 & -\$29,651 \\
\bottomrule
\end{tabular}}
\vspace{0.6em}
\resizebox{\textwidth}{!}{\begin{tabular}{lrrrrrr}
\toprule
\multicolumn{7}{l}{\textit{Panel B: Means by realized choice}} \\
Realized choice & Minpaku operating profit & Hotel operating profit & Minpaku cost & Hotel cost & Minpaku net payoff & Hotel net payoff \\
\midrule
Minpaku & \$5,794 & \$6,634 & \$25,446 & \$40,077 & -\$19,652 & -\$33,443 \\
Hotel & \$5,214 & \$6,083 & \$28,331 & \$24,518 & -\$23,117 & -\$18,435 \\
Non-participation & \$4,840 & \$5,527 & \$31,490 & \$42,734 & -\$26,625 & -\$37,208 \\
\bottomrule
\end{tabular}}
\begin{minipage}{0.98\textwidth}
\footnotesize Notes: All measures are in U.S. dollars. Formalization costs are annual profit equivalents. Net payoff is potential operating profit minus the corresponding formalization cost equivalent. Potential Minpaku profit and net payoff are unavailable where Minpaku operation is prohibited. The correlation between Minpaku and Hotel formalization cost equivalents is 0.338. The correlations between potential profit and its corresponding formalization cost are -0.038 for Minpaku and 0.041 for Hotel.
\end{minipage}
\end{table}
 
\section{Counterfactuals}
We use the estimated model to compare three regulatory regimes: a regime without
Minpaku, the observed regime in which Minpaku is subject to a night cap, and a
regime in which Minpaku is available without the night cap. We hold the estimated
demand, marginal-cost, and formalization-cost parameters fixed and solve for
equilibrium under each regime. We compare formalization choices, legal-status
composition, total nights, prices, and selection among formalized suppliers.

\subsection{Entrant Pool}

A key issue is that we do not observe the full post-reform entrant pool. In
particular, some hosts may be potential post-reform entrants even though they are
active neither before the reform nor immediately after the reform. Therefore, the
counterfactual entrant pool cannot be defined only by listings observed in the
post-reform cross section.

Let \(\overline{\mathcal I}^{\ell}(m)\) denote the set of listings observed as
active in market \(m\) in period \(\ell\). We approximate the post-reform
potential entrant pool by

\[
\mathcal I^{cf}(m)
=
\overline{\mathcal I}^{pre}(m)
\cup
\left(
\bigcup_{\ell=post}^{2024}
\overline{\mathcal I}^{\ell}(m)
\right).
\]

The idea is that later entrants reveal hosts who were capable of operating on the
platform but delayed entry. This approximation is especially relevant because the
market was recovering from the COVID shock and expanding over 2019--2024, so some
hosts who did not enter immediately after the reform may nevertheless have been
part of the relevant potential entrant pool. Hosts never observed by 2024 are
assumed to have sufficiently high entry costs or sufficiently low profitability
and are excluded from the counterfactual entrant pool.

All counterfactual fixed points and welfare calculations below are computed over
\(\mathcal I^{cf}(m)\), unless otherwise stated. This ensures that the
counterfactuals allow both observed incumbents and delayed entrants to respond to
alternative policies.

\subsection{The Importance and Limits of Lower Tier Formalization}

Our estimates indicate that Minpaku offers a less demanding formalization
route than Hotel status, but that its economic burden remains substantial.
We use two counterfactuals to assess both the importance and the limits of
this lower formalization tier. First, we remove Minpaku from the choice set.
Second, we retain Minpaku but remove its night cap. Comparing these regimes
with the observed regime reveals whether Minpaku meaningfully expands formal
participation and whether the night cap, rather than the fixed burden of
formalization, is the principal constraint on participation. For each regime,
we solve the full equilibrium while holding the estimated demand, marginal
cost, and formalization burden parameters fixed.

We also summarize the three regimes using guest, host, and total surplus.
Under regime \(s\), guest surplus is
\[
CS^s
=
\sum_m
\frac{M_m}{\alpha}
\log A^s(m).
\]
Let \(\mathcal K^s\) denote the set of available formal statuses under regime
\(s\), and let \(F^{PE}_{ik}\) denote the profit-equivalent formalization cost
for listing \(i\) under status \(k\). Host surplus is
\[
PS^s
=
\sum_m
\sum_{i\in\mathcal I^{cf}(m)}
\frac{w_i}{\rho}
\log
\left[
1+
\sum_{k\in\mathcal K^s}
\exp
\left\{
\rho
\left(
\pi^s_{ikm}-F^{PE}_{ik}
\right)
\right\}
\right],
\]
where \(w_i\) is the listing weight and the outside option is normalized to
zero. Total surplus is
\[
TS^s=CS^s+PS^s.
\]
We omit the common Euler-constant terms, which do not affect comparisons
across regimes.

\begin{table}[!htbp]
\centering
\caption{Minpaku Availability, the Night Cap, and Supplier Selection}
\label{tab:formalization_tier_counterfactual}
\small
\resizebox{\textwidth}{!}{\begin{tabular}{lrrr}
\toprule
& No Minpaku & Minpaku with night cap & Minpaku without night cap \\
\midrule
\multicolumn{4}{l}{\textit{Panel A: Formalization and market outcomes}} \\
Expected Minpaku formalizations (\% of potential pool) & 0.0 & 5.2 & 7.1 \\
Expected Hotel formalizations (\% of potential pool) & 3.8 & 3.5 & 2.8 \\
Expected total formalizations (\% of potential pool) & 3.8 & 8.7 & 9.9 \\
Total nights (observed regime = 100) & 64.8 & 100.0 & 158.9 \\
Nights per formalized supplier & 267 & 179 & 249 \\
Quantity-weighted nightly price (USD) & 171.88 & 148.73 & 133.35 \\
\addlinespace
\multicolumn{4}{l}{\textit{Panel B: Selection among formalized suppliers}} \\
Recovered demand quality & -3.91 & -5.15 & -5.10 \\
Marginal cost per night (USD) & 73.92 & 69.06 & 69.28 \\
Profit-equivalent formalization burden (USD) & 29,150 & 26,843 & 26,087 \\
Guest capacity & 5.84 & 5.50 & 5.47 \\
Commercial lodging share (\%) & 22.5 & 12.9 & 12.0 \\
\addlinespace
\multicolumn{4}{l}{\textit{Panel C: Surplus (observed regime = 100)}} \\
Guest surplus & 64.6 & 100.0 & 159.7 \\
Host surplus & 60.5 & 100.0 & 120.4 \\
Total surplus & 61.6 & 100.0 & 131.6 \\
\bottomrule
\end{tabular}
}
\begin{minipage}{0.96\textwidth}
\footnotesize
\textit{Notes:} Each column reports equilibrium outcomes under the indicated regime, solved over the same potential supplier pool and ward support. The middle column is the observed regime. Formalization rows are percentages of the same potential supplier pool, so the Minpaku and Hotel rates sum to the total rate before rounding. Total nights and the surplus measures are indexed to the observed regime (= 100); total surplus is computed in levels before indexing. Panel B reports formalization-probability-weighted means among formalized suppliers. The no-night-cap regime removes the Minpaku 180-night cap while retaining the other local restrictions encoded in the solved scenario. The surplus measures exclude housing, neighborhood, safety, and fiscal effects.
\end{minipage}
\end{table}
 
Table~\ref{tab:formalization_tier_counterfactual} compares regimes over a
common potential supplier pool and common ward support. Removing Minpaku
reduces the formalization rate from 8.7 to 3.8 percent. The gain from
making Minpaku available comes mostly from additional formalization.
Hotel participation falls only modestly, from 3.8 to 3.5 percent of the
potential pool. Without Minpaku, total nights are 35.2 percent lower and
quantity-weighted nightly prices are 15.6 percent higher than in the
observed regime. The lower-tier option brings in suppliers that operate
fewer nights on average.

Minpaku also changes the composition of formalized suppliers. Adding the
option lowers average guest capacity from 5.84 to 5.50 and reduces the
commercial-lodging share from 22.5 to 12.9 percent. Average recovered
demand quality, marginal cost, and formalization burden are lower among
the suppliers that formalize under the observed regime.

Removing the night cap while retaining the other local restrictions encoded
in the counterfactual increases the formalization rate by 1.2 percentage
points, from 8.7 to 9.9 percent. The Minpaku share rises from 5.2 to
7.1 percent of the potential pool, while the Hotel share falls from 3.5
to 2.8 percent. Total nights rise by 58.9 percent and quantity-weighted
nightly prices fall by 10.3 percent. Nights per formalized supplier rise
from 179 to 249, while average characteristics of formalized listings
change relatively little.

Without Minpaku, guest and host surplus are 35.4 and 39.5 percent lower,
respectively, than in the observed regime, and total surplus is 38.4
percent lower. Removing the night cap increases guest surplus by 59.7
percent and host surplus by 20.4 percent, raising total surplus by 31.6
percent. These estimates exclude housing, neighborhood, safety, and
fiscal effects. Making Minpaku available principally expands formal
participation, while removing the cap chiefly increases operating scale
among formalized suppliers.

\section{Conclusion}

This paper estimates how fixed formalization costs and operating-scale restrictions shape participation and supplier selection. Japan's Minpaku Law gave previously active listings a choice among capped Minpaku status, uncapped Hotel status, and platform non-participation. Combining pre-reform operating histories with post-reform choices, we estimate mean annual profit-equivalent costs of \$31,084 for Minpaku and \$42,154 for Hotel. In April 2019, 92.1 percent of the estimation cohort were no longer active on the platform. Realized choices sort on estimated formalization costs, which are only weakly correlated with potential operating profits.

In our simulations, making Minpaku available increases formal participation relative to a hotel-license-only regime. The cap mainly affects nights supplied rather than the number of registrations. Our estimates measure private costs and platform participation. The surplus measures exclude housing, neighborhood, safety, and fiscal effects. We do not assess whether the benefits of the reform or the night cap justify their costs.

\clearpage
\bibliographystyle{ecca}
\bibliography{airbnb}

\begin{thebibliography}{38}
\providecommand{\natexlab}[1]{#1}

\bibitem[{Acemoglu \textit{et~al.}(2005)Acemoglu, Johnson and
  Robinson}]{AcemogluJohnsonRobinson2005}
\textsc{Acemoglu, D.}, \textsc{Johnson, S.} and \textsc{Robinson, J.~A.}
  (2005). Institutions as a fundamental cause of long-run growth. In P.~Aghion
  and S.~N. Durlauf (eds.), \textit{Handbook of Economic Growth}, vol.~1,
  ~\textit{6}, Amsterdam: Elsevier, pp. 385--472, part A.

\bibitem[{{Airbnb}(n.d.)}]{airbnb_japan_deactivation}
\textsc{{Airbnb}} (n.d.). How do changes to the japanese hotels and inns act
  affect hosting on {Airbnb}? \url{https://www.airbnb.com/help/article/2353}.

\bibitem[{Almagro and Dom{\'\i}nguez-Iino(2025)}]{almagro2025location}
\textsc{Almagro, M.} and \textsc{Dom{\'\i}nguez-Iino, T.} (2025). Location
  sorting and endogenous amenities: Evidence from amsterdam.
  \textit{Econometrica}, \textbf{93}~(3), 1031--1071.

\bibitem[{Alvarez \textit{et~al.}(2022)Alvarez, Pessoa and
  Souza}]{AlvarezPessoaSouza2022}
\textsc{Alvarez, B.}, \textsc{Pessoa, J.~P.} and \textsc{Souza, A.~P.} (2022).
  \textit{Firm Size Distribution and Informality Effects of a Revenue-Dependent
  Tax Policy}. Working Paper 561, {FGV S{\~a}o Paulo School of Economics}.

\bibitem[{Barron \textit{et~al.}(2021)Barron, Kung and
  Proserpio}]{barron2021effect}
\textsc{Barron, K.}, \textsc{Kung, E.} and \textsc{Proserpio, D.} (2021). The
  effect of home-sharing on house prices and rents: Evidence from airbnb.
  \textit{Marketing Science}, \textbf{40}~(1), 23--47.

\bibitem[{Benhassine \textit{et~al.}(2018)Benhassine, McKenzie, Pouliquen and
  Santini}]{BenhassineEtAl2018}
\textsc{Benhassine, N.}, \textsc{McKenzie, D.}, \textsc{Pouliquen, V.} and
  \textsc{Santini, M.} (2018). Does inducing informal firms to formalize make
  sense? experimental evidence from {Benin}. \textit{Journal of Public
  Economics}, \textbf{157}, 1--14.

\bibitem[{Besanko \textit{et~al.}(1990)Besanko, Perry and
  Spady}]{besanko1990logit}
\textsc{Besanko, D.}, \textsc{Perry, M.~K.} and \textsc{Spady, R.~H.} (1990).
  The logit model of monopolistic competition: Brand diversity. \textit{The
  Journal of Industrial Economics}, pp. 397--415.

\bibitem[{Bibler \textit{et~al.}(2025)Bibler, Teltser and
  Tremblay}]{bibler2025short}
\textsc{Bibler, A.~J.}, \textsc{Teltser, K.~F.} and \textsc{Tremblay, M.~J.}
  (2025). How do short-term rental regulations affect market outcomes? evidence
  from san francisco's airbnb registration requirement. \textit{Real Estate
  Economics}, \textbf{53}~(4), 841--868.

\bibitem[{Bosch \textit{et~al.}(2026)Bosch, Cruces, Gonz{\'a}lez and
  Silva-Porto}]{BoschEtAl2026}
\textsc{Bosch, M.}, \textsc{Cruces, G.}, \textsc{Gonz{\'a}lez, S.} and
  \textsc{Silva-Porto, M.~T.} (2026). Large firms and the intensive margin of
  labor informality: Evidence from an enforcement intervention in {Peru}.
  \textit{Journal of Development Economics}, \textbf{180}, 103679.

\bibitem[{{de Mel} \textit{et~al.}(2013){de Mel}, McKenzie and
  Woodruff}]{deMelEtAl2013}
\textsc{{de Mel}, S.}, \textsc{McKenzie, D.} and \textsc{Woodruff, C.} (2013).
  The demand for, and consequences of, formalization among informal firms in
  {Sri Lanka}. \textit{American Economic Journal: Applied Economics},
  \textbf{5}~(2), 122--150.

\bibitem[{Djankov \textit{et~al.}(2002)Djankov, La~Porta, Lopez-de Silanes and
  Shleifer}]{djankov2002regulation}
\textsc{Djankov, S.}, \textsc{La~Porta, R.}, \textsc{Lopez-de Silanes, F.} and
  \textsc{Shleifer, A.} (2002). The regulation of entry. \textit{The quarterly
  Journal of economics}, \textbf{117}~(1), 1--37.

\bibitem[{Duso \textit{et~al.}(2024)Duso, Michelsen, Schaefer and
  Tran}]{duso2024airbnb}
\textsc{Duso, T.}, \textsc{Michelsen, C.}, \textsc{Schaefer, M.} and
  \textsc{Tran, K.~D.} (2024). Airbnb and rental markets: Evidence from berlin.
  \textit{Regional Science and Urban Economics}, \textbf{106}, 104007.

\bibitem[{Farias and Hsu~Rocha(2026)}]{FariasHsuRocha2026}
\textsc{Farias, A.} and \textsc{Hsu~Rocha, R.} (2026). Formalizing
  microentrepreneurs through targeted tax systems: Evidence from {Brazil}.
  \textit{Journal of Public Economics}, \textbf{259}, 105677.

\bibitem[{Farronato and Fradkin(2022)}]{farronato2022welfare}
\textsc{Farronato, C.} and \textsc{Fradkin, A.} (2022). The welfare effects of
  peer entry: the case of airbnb and the accommodation industry.
  \textit{American Economic Review}, \textbf{112}~(6), 1782--1817.

\bibitem[{Fradkin(2017)}]{fradkin2017search}
\textsc{Fradkin, A.} (2017). Search, matching, and the role of digital
  marketplace design in enabling trade: Evidence from airbnb. \textit{Matching,
  and the Role of Digital Marketplace Design in Enabling Trade: Evidence from
  Airbnb (March 21, 2017)}.

\bibitem[{Galiani \textit{et~al.}(2017)Galiani, Mel{\'e}ndez and {Navajas
  Ahumada}}]{GalianiEtAl2017}
\textsc{Galiani, S.}, \textsc{Mel{\'e}ndez, M.} and \textsc{{Navajas Ahumada},
  C.} (2017). On the effect of the costs of operating formally: New
  experimental evidence. \textit{Labour Economics}, \textbf{45}, 143--157.

\bibitem[{Garcia-L{\'o}pez \textit{et~al.}(2020)Garcia-L{\'o}pez,
  Jofre-Monseny, Mart{\'\i}nez-Mazza and Seg{\'u}}]{garcia2020short}
\textsc{Garcia-L{\'o}pez, M.-{\`A}.}, \textsc{Jofre-Monseny, J.},
  \textsc{Mart{\'\i}nez-Mazza, R.} and \textsc{Seg{\'u}, M.} (2020). Do
  short-term rental platforms affect housing markets? evidence from airbnb in
  barcelona. \textit{Journal of Urban Economics}, \textbf{119}, 103278.

\bibitem[{Garicano \textit{et~al.}(2016)Garicano, Lelarge and
  Van~Reenen}]{garicano2016firm}
\textsc{Garicano, L.}, \textsc{Lelarge, C.} and \textsc{Van~Reenen, J.} (2016).
  Firm size distortions and the productivity distribution: Evidence from
  france. \textit{American Economic Review}, \textbf{106}~(11), 3439--3479.

\bibitem[{Gau{\ss} \textit{et~al.}(2024)Gau{\ss}, Gensler, Kortenhaus, Riedel
  and Schneider}]{gauss2024regulating}
\textsc{Gau{\ss}, P.}, \textsc{Gensler, S.}, \textsc{Kortenhaus, M.},
  \textsc{Riedel, N.} and \textsc{Schneider, A.} (2024). Regulating the sharing
  economy: The effects of day caps on short-and long-term rental markets and
  stakeholder outcomes. \textit{Journal of the Academy of Marketing Science},
  \textbf{52}~(6), 1627--1650.

\bibitem[{{Government of Japan}(2024)}]{minpaku_guidelines}
\textsc{{Government of Japan}} (2024). Enforcement guidelines for the {Private
  Lodging Business Act}.
  \url{https://www.mlit.go.jp/kankocho/minpaku/content/001622384.pdf}, issued
  December 26, 2017, revised December 24, 2024.

\bibitem[{Guha \textit{et~al.}(2026)Guha, Meggiorin and Belo}]{GuhaEtAl2026}
\textsc{Guha, S.}, \textsc{Meggiorin, K.} and \textsc{Belo, R.} (2026). Before
  the law takes effect: Provider anticipatory behavior, {{SSRN} Working Paper}.

\bibitem[{Harju \textit{et~al.}(2019)Harju, Matikka and
  Rauhanen}]{harju2019compliance}
\textsc{Harju, J.}, \textsc{Matikka, T.} and \textsc{Rauhanen, T.} (2019).
  Compliance costs vs. tax incentives: Why do entrepreneurs respond to
  size-based regulations? \textit{Journal of Public Economics}, \textbf{173},
  139--164.

\bibitem[{Horn and Merante(2017)}]{horn2017home}
\textsc{Horn, K.} and \textsc{Merante, M.} (2017). Is home sharing driving up
  rents? evidence from airbnb in boston. \textit{Journal of housing economics},
  \textbf{38}, 14--24.

\bibitem[{Huang(2024)}]{huang2024pricing}
\textsc{Huang, Y.} (2024). Pricing frictions and platform remedies: the case of
  airbnb. \textit{Available at SSRN 3767103}.

\bibitem[{Imbert and Ulyssea(2026)}]{imbert2026rural}
\textsc{Imbert, C.} and \textsc{Ulyssea, G.} (2026). Rural migrants and urban
  informality: Evidence from brazil. \textit{Econometrica}, \textbf{94}~(3),
  911--939.

\bibitem[{{Japan Tourism Agency}(2022)}]{jta_minpaku_survey_2022}
\textsc{{Japan Tourism Agency}} (2022).
  \textit{{住宅宿泊事業の実態調査} [{Survey on the Actual Conditions
  of Residential Lodging Businesses}]}. Tech. rep., {Ministry of Land,
  Infrastructure, Transport and Tourism}, in Japanese.

\bibitem[{{Japan Tourism Agency}(n.d.)}]{jta_minpaku_host_safety}
\textsc{{Japan Tourism Agency}} (n.d.). Safety measures for private lodging
  operators.
  \url{https://www.mlit.go.jp/kankocho/minpaku/business/host/responsibility01.html}.

\bibitem[{Jensen and Weigel(2026)}]{JensenWeigel2026}
\textsc{Jensen, A.~D.} and \textsc{Weigel, J.~L.} (2026). No taxation without
  administration: Bringing the state back into the public finance of developing
  countries. \textit{Journal of Economic Literature}, \textbf{64}~(1),
  246--280.

\bibitem[{Jin \textit{et~al.}(2024)Jin, Wagman and Zhong}]{jin2024effects}
\textsc{Jin, G.~Z.}, \textsc{Wagman, L.} and \textsc{Zhong, M.} (2024). The
  effects of short-term rental regulation: Insights from chicago.
  \textit{International Journal of Industrial Organization}, \textbf{96},
  103087.

\bibitem[{Klapper \textit{et~al.}(2006)Klapper, Laeven and
  Rajan}]{klapper2006entry}
\textsc{Klapper, L.}, \textsc{Laeven, L.} and \textsc{Rajan, R.} (2006). Entry
  regulation as a barrier to entrepreneurship. \textit{Journal of financial
  economics}, \textbf{82}~(3), 591--629.

\bibitem[{Koster \textit{et~al.}(2021)Koster, Van~Ommeren and
  Volkhausen}]{koster2021short}
\textsc{Koster, H.~R.}, \textsc{Van~Ommeren, J.} and \textsc{Volkhausen, N.}
  (2021). Short-term rentals and the housing market: Quasi-experimental
  evidence from airbnb in los angeles. \textit{Journal of Urban Economics},
  \textbf{124}, 103356.

\bibitem[{Lee and Zhang(2017)}]{LeeZhang2017}
\textsc{Lee, M.~M.} and \textsc{Zhang, N.} (2017). Legibility and the
  informational foundations of state capacity. \textit{The Journal of
  Politics}, \textbf{79}~(1), 118--132.

\bibitem[{Li and Srinivasan(2019)}]{li2019competitive}
\textsc{Li, H.} and \textsc{Srinivasan, K.} (2019). Competitive dynamics in the
  sharing economy: An analysis in the context of airbnb and hotels.
  \textit{Marketing Science}, \textbf{38}~(3), 365--391.

\bibitem[{Poschke(2010)}]{poschke2010regulation}
\textsc{Poschke, M.} (2010). The regulation of entry and aggregate
  productivity. \textit{The Economic Journal}, \textbf{120}~(549), 1175--1200.

\bibitem[{Ryan(2012)}]{ryan2012costs}
\textsc{Ryan, S.~P.} (2012). The costs of environmental regulation in a
  concentrated industry. \textit{Econometrica}, \textbf{80}~(3), 1019--1061.

\bibitem[{Suzuki(2013)}]{suzuki2013land}
\textsc{Suzuki, J.} (2013). Land use regulation as a barrier to entry: evidence
  from the texas lodging industry. \textit{International Economic Review},
  \textbf{54}~(2), 495--523.

\bibitem[{Ulyssea(2018)}]{ulyssea2018firms}
\textsc{Ulyssea, G.} (2018). Firms, informality, and development: Theory and
  evidence from brazil. \textit{American Economic Review}, \textbf{108}~(8),
  2015--2047.

\bibitem[{Zervas \textit{et~al.}(2017)Zervas, Proserpio and
  Byers}]{zervas2017rise}
\textsc{Zervas, G.}, \textsc{Proserpio, D.} and \textsc{Byers, J.~W.} (2017).
  The rise of the sharing economy: Estimating the impact of airbnb on the hotel
  industry. \textit{Journal of marketing research}, \textbf{54}~(5), 687--705.

\end{thebibliography}

\clearpage
\appendix

\setcounter{table}{0}
\renewcommand{\thetable}{A\arabic{table}}
\renewcommand{\theHtable}{appendix.A\arabic{table}}
\setcounter{figure}{0}
\renewcommand{\thefigure}{A\arabic{figure}}
\renewcommand{\theHfigure}{appendix.A\arabic{figure}}

\section{Appendix}
\subsection{Institutional Details}\label{sec:institutional_details}

Tables~\ref{tab:minpaku_regs_part1} and~\ref{tab:minpaku_regs_part2} summarize ward-level \textit{uwanose jorei} as supplementary ordinances of Minpaku regulation in Tokyo's 23 wards as of 2018.

\begin{sidewaystable}[h]
    \centering
    \caption{Summary of Minpaku Regulations in Tokyo's 23 Wards as of 2018 (Part 1 of 2)}
    \label{tab:minpaku_regs_part1}
    \scriptsize
    \setlength{\tabcolsep}{5.3pt}
    \begin{tabular}{@{}llcp{3cm}p{2.5cm}p{2.5cm}p{3cm}p{4cm}@{}}
    \toprule
    \textbf{Ward} & \textbf{Reg. Type} & \textbf{Effective Date} & \textbf{Residential Zones} & \textbf{Commercial Zones} & \textbf{Industrial Zones} & \textbf{Other Zones} & \textbf{Key Conduct Regulations} \\
    \midrule

    Chiyoda & 1 + 2 & June 15, 2018 & No restrictions & No restrictions & No restrictions & Weekday operations restricted around schools \& educational districts. & Prior notification to neighbors; On-site or on-call manager required; Submission of additional documents. \\
    Chuo & 1 + 2 & June 15, 2018 & Prohibited Mon (noon) - Sat (noon) & Prohibited Mon (noon) - Sat (noon) & Prohibited Mon (noon) - Sat (noon) & Prohibited Mon (noon) - Sat (noon) across the {entire ward}. & Prior notification to neighbors; Complaint record-keeping; Proper waste disposal rules. \\
    Minato & 1 + 2 & June 15, 2018 & Prohibited during specific long periods (non-owner-occupied). & No restrictions & No restrictions & Prohibited during specific long periods in educational districts (non-owner-occupied). & Prior notification to neighbors; Subject to guidance and business improvement orders. \\
    Shinjuku & 1 + 2 & June 15, 2018 & Prohibited Mon (noon) - Fri (noon) in exclusive residential zones. & No restrictions & No restrictions & No restrictions & Prior notification to neighbors; Complaint record-keeping; Proper waste disposal rules. \\
    Bunkyo & 1 + 2 & June 15, 2018 & Prohibited Sun (noon) - Fri (noon). & No restrictions & Prohibited Sun (noon) - Fri (noon) in quasi-industrial zones. & Prohibited Sun (noon) - Fri (noon) in educational districts. & Prior notification to neighbors; Complaint record-keeping; Proper waste disposal rules. \\
    Taito & 1 + 2 & June 15, 2018 & Prohibited Mon (noon) - Sat (noon) (non-owner-occupied). & Prohibited Mon (noon) - Sat (noon) (non-owner-occupied). & Prohibited Mon (noon) - Sat (noon) (non-owner-occupied). & Prohibited Mon (noon) - Sat (noon) across the entire ward (non-owner-occupied). & Public disclosure of violators; Prior notification to neighbors; Complaint record-keeping. \\
    Sumida & NA & Not Applicable & No ordinance restrictions & No ordinance restrictions & No ordinance restrictions & No ordinance restrictions & No ordinance regulations. \\
    Koto & 1 + 2 & June 15, 2018 & Prohibited Mon (noon) - Sat (noon). & Prohibited Mon (noon) - Sat (noon). & Prohibited Mon (noon) - Sat (noon). & Prohibited Mon (noon) - Sat (noon) across the {entire ward}. & Subject to guidance and advisories; Prior notification to neighbors; Complaint record-keeping. \\
    Shinagawa & 1 + 2 & June 15, 2018 & Prohibited Sun (noon) - Sat (noon). & No restrictions & Prohibited Sun (noon) - Sat (noon). & Prohibited Sun (noon) - Sat (noon). & Prior notification to neighbors; Complaint record-keeping; Proper waste disposal rules. \\
    Meguro & 1 + 2 & June 15, 2018 & Prohibited Sun (noon) - Fri (noon). & Prohibited Sun (noon) - Fri (noon). & Prohibited Sun (noon) - Fri (noon). & Prohibited Sun (noon) - Fri (noon) across the {entire ward}. & Prior notification to neighbors; Complaint record-keeping; Proper waste disposal rules. \\
    Ota & 1 + 2 & June 15, 2018 & {Banned year-round} in exclusive residential zones. & No restrictions & {Banned year-round} in industrial zones. & {Banned year-round} in educational districts; Prohibited on weekdays around schools. & Subject to improvement advisories; Certification mark system; Prior notification to neighbors. \\

    \bottomrule
    \end{tabular}
    \parbox{\linewidth}{\scriptsize {Note:} "Reg. Type" 1 = Area/Time restrictions only; 2 = Conduct regulations only; 1+2 = Both. NA = No ward-specific ordinance was enacted. "No ordinance restrictions" indicates the absence of supplementary local rules, but all activities are still subject to the national Minpaku Law's 180-day annual cap.}
\end{sidewaystable}

\begin{sidewaystable}[h]
    \centering
    \caption{Summary of Minpaku Regulations in Tokyo's 23 Wards as of 2018 (Part 2 of 2)}
    \label{tab:minpaku_regs_part2}
    \scriptsize
    \setlength{\tabcolsep}{5.3pt}
    \begin{tabular}{@{}llcp{3cm}p{2.5cm}p{2.5cm}p{3cm}p{4cm}@{}}
    \toprule
    \textbf{Ward} & \textbf{Reg. Type} & \textbf{Effective Date} & \textbf{Residential Zones} & \textbf{Commercial Zones} & \textbf{Industrial Zones} & \textbf{Other Zones} & \textbf{Key Conduct Regulations} \\
    \midrule
    
    Setagaya & 1 & June 15, 2018 & Prohibited Mon (noon) - Sat (noon) in exclusive residential zones. & No restrictions & No restrictions & No restrictions & (No conduct regulations). \\
    Shibuya & 1 + 2 & June 15, 2018 & Prohibited during specific long periods in exclusive residential zones. & No restrictions & No restrictions & Prohibited during specific long periods in educational districts. & Subject to on-site inspections; Prior notification to neighbors; Penalty (fine) provisions. \\
    Nakano & 1 + 2 & June 15, 2018 & Prohibited Mon (noon) - Fri (noon) in exclusive residential zones. & No restrictions & No restrictions & No restrictions & Submission of additional documents; Prior notification to neighbors; Complaint record-keeping. \\
    Suginami & 1 & June 15, 2018 & Prohibited Mon (noon) - Fri (noon) in exclusive residential zones (non-owner-occupied). & No restrictions & No restrictions & No restrictions & (No conduct regulations). \\
    Toshima & 2 & June 15, 2018 & No restrictions & No restrictions & No restrictions & No restrictions & Submission of additional documents; Prior notification to neighbors; Complaint record-keeping. \\
    Kita & NA & Not Applicable & No ordinance restrictions & No ordinance restrictions & No ordinance restrictions & No ordinance restrictions & No ordinance regulations. \\
    Arakawa & 1 + 2 & June 15, 2018 & Prohibited Mon (noon) - Sat (noon). & Prohibited Mon (noon) - Sat (noon). & Prohibited Mon (noon) - Sat (noon). & Prohibited Mon (noon) - Sat (noon) across the {entire ward}. & On-site manager required; Subject to guidance, advisories, and public disclosure. \\
    Itabashi & 1 & June 15, 2018 & Prohibited Sun (noon) - Fri (noon) in exclusive residential zones. & No restrictions & No restrictions & No restrictions & (No conduct regulations). \\
    Nerima & 1 + 2 & June 15, 2018 & Prohibited Mon (noon) - Fri (noon) in residential zones. & No restrictions & No restrictions & No restrictions & Prior notification to neighbors; Complaint record-keeping; Proper waste disposal rules. \\
    Adachi & 1 + 2 & June 15, 2018 & Prohibited Mon (noon) - Fri (noon) in exclusive residential zones. & No restrictions & No restrictions & No restrictions & Prior notification to neighbors; Complaint record-keeping; Proper waste disposal rules. \\
    Katsushika & NA & Not Applicable & No ordinance restrictions & No ordinance restrictions & No ordinance restrictions & No ordinance restrictions & No ordinance regulations. \\
    Edogawa & NA & Not Applicable & No ordinance restrictions & No ordinance restrictions & No ordinance restrictions & No ordinance restrictions & No ordinance regulations. \\

    \bottomrule
    \end{tabular}
    \parbox{\linewidth}{\scriptsize {Note:} "Reg. Type" 1 = Area/Time restrictions only; 2 = Conduct regulations only; 1+2 = Both. NA = No ward-specific ordinance was enacted. "No ordinance restrictions" indicates the absence of supplementary local rules, but all activities are still subject to the national Minpaku Law's 180-day annual cap.}
\end{sidewaystable}

\subsection{Supplementary Descriptive Evidence}\label{sec:supplementary_descriptive_evidence}

\begin{table}[!ht]
\centering
\caption{Pre-Reform Characteristics by Post-Reform Status}
\label{tab:pre_reform_characteristics_by_post_reform_status}
\begingroup
\renewcommand{\arraystretch}{1.2}
\resizebox{\linewidth}{!}{\begin{tabular}{@{}llrrrrrr@{}}
\toprule
Characteristic & Status & Listing share (\%) & Mean & SD & P25 & Median & P75 \\
\midrule
Average daily rate (USD) & Hotel & 2.0 & 95.5 & 84.4 & 44.8 & 68.7 & 109.2 \\
Cumulative number of ratings & Hotel & 2.0 & 51.7 & 40.4 & 19.0 & 47.0 & 70.5 \\
Entire home/apartment (\%) & Hotel & 2.0 & 66.8 & 47.2 & 0.0 & 100.0 & 100.0 \\
Booking value index & Hotel & 2.0 & 144.1 & 164.8 & 41.2 & 94.5 & 191.3 \\
Guest capacity & Hotel & 2.0 & 4.8 & 3.4 & 2.0 & 4.0 & 6.0 \\
Host tenure (years) & Hotel & 2.0 & 2.2 & 0.8 & 1.5 & 2.0 & 2.7 \\
Nights stayed & Hotel & 2.0 & 181.9 & 113.0 & 74.5 & 187.0 & 289.5 \\
Average daily rate (USD) & Minpaku & 3.9 & 104.2 & 81.0 & 55.5 & 83.1 & 126.2 \\
Cumulative number of ratings & Minpaku & 3.9 & 60.1 & 38.5 & 29.0 & 55.0 & 85.0 \\
Entire home/apartment (\%) & Minpaku & 3.9 & 76.6 & 42.4 & 100.0 & 100.0 & 100.0 \\
Booking value index & Minpaku & 3.9 & 196.5 & 178.5 & 71.3 & 157.3 & 268.2 \\
Guest capacity & Minpaku & 3.9 & 5.0 & 3.3 & 3.0 & 4.0 & 6.0 \\
Host tenure (years) & Minpaku & 3.9 & 2.3 & 0.9 & 1.7 & 2.1 & 2.7 \\
Nights stayed & Minpaku & 3.9 & 213.0 & 97.3 & 142.5 & 239.0 & 292.8 \\
Average daily rate (USD) & Non-participation & 94.0 & 80.7 & 60.7 & 45.0 & 70.2 & 97.9 \\
Cumulative number of ratings & Non-participation & 94.0 & 38.5 & 35.8 & 8.0 & 30.0 & 60.0 \\
Entire home/apartment (\%) & Non-participation & 94.0 & 73.7 & 44.0 & 0.0 & 100.0 & 100.0 \\
Booking value index & Non-participation & 94.0 & 95.0 & 110.8 & 10.4 & 53.6 & 149.2 \\
Guest capacity & Non-participation & 94.0 & 4.0 & 2.7 & 2.0 & 3.0 & 5.0 \\
Host tenure (years) & Non-participation & 94.0 & 2.1 & 1.1 & 1.3 & 2.0 & 2.6 \\
Nights stayed & Non-participation & 94.0 & 134.1 & 114.9 & 23.0 & 109.0 & 245.0 \\
\bottomrule
\end{tabular}}
\endgroup
\par\smallskip
\begin{minipage}{\linewidth}\footnotesize Notes: Descriptive cohort active in the supplied analytical panel on April 1, 2017, grouped by April 1, 2019 status. Listings absent from the April 2019 active panel are classified as Non-participation. Active listings with missing recorded status are excluded from the status comparison. Listing share is each status group's share of listings included in the table. Booking value is shown as an index to the pooled table-sample mean (= 100), with standard deviations in the same index units; absolute booking value is confidential. Listings-per-host statistics are omitted.\end{minipage}
\end{table}
 
\begin{table}[!ht]
\centering
\caption{Composition of April 2019 Formal Listings}
\label{tab:formal_listing_composition_april_2019}
\begin{tabular}{llr}
\toprule
Status & Cohort & Share within status (\%) \\
\midrule
Hotel & Incumbent & 34.7 \\
Hotel & New entrant & 65.3 \\
Minpaku & Incumbent & 30.2 \\
Minpaku & New entrant & 69.8 \\
\bottomrule
\end{tabular}
\par\smallskip
\begin{minipage}{\linewidth}\footnotesize Notes: Eligible active Hotel and Minpaku listings in April 2019. Incumbents were first observed before July 2018; new entrants on or after July 2018. First observation is in the supplied full panel, not necessarily property or operator entry. Economic Zoning listings in either the June 2018 or April 2019 snapshot are excluded. Listing counts are omitted; shares are percentages within each status.\end{minipage}
\end{table}

\section{Simulation Appendix}

This appendix evaluates the finite-sample performance of the three-stage estimator of Section~\ref{sec:estimation} on data generated from the model of Section~\ref{sec:model_choice}. We report results for the configuration closest to the empirical application, but the conclusions are not specific to it: in a coarser screening factorial of \(162\) designs---varying the shock correlation between zero and \(0.8\), the number of hosts per market between \(40\) and \(160\), the cap tightness \(K_M/K_H\) between \(0.25\) and one, the level of Minpaku entry costs, and the market size between \(500\) and \(1{,}000\)---the estimator delivers the same qualitative pattern of small bias for every parameter, with one instructive exception: designs that combine few hosts with a large market size leave almost no hosts choosing non-participation. In those designs, the entry-cost intercepts, which are identified from participation choices, become erratic. The configuration reported below sits well inside the region where identification is healthy.

\subsection{Setup}\label{sec:mc_setup}

The empirical strategy rests on a chain of nonstandard steps: demand parameters are estimated from pre-reform data with cost shifters instrumenting for price, marginal costs and unobserved qualities are recovered by inverting share and pricing equations, an equilibrium aggregator is reconstructed from observed quantities, and entry-cost parameters are estimated from a discrete choice over profits that are themselves estimated objects and kinked at the night cap. Each stage uses a distinct margin in the data to recover a corresponding model object, so the procedure should perform well in samples comparable in size to the empirical application. We therefore simulate economies from the model at known parameters and apply the estimator exactly as in the empirical application, in order to validate, at samples of empirical size, both the estimator's ability to recover the model primitives and the model's ability to reproduce the bunching patterns that the night-cap regulation generates.

Each simulated economy follows the model of Section~\ref{sec:model_choice}. Traveler \(j\)'s utility from staying with host \(i\) in market \(m\) is
\[
u_{ij}=-\alpha p_i+x_i^{d\prime}\beta+\xi_i+\epsilon_{ij},
\]
with iid Type-I Extreme Value taste shocks \(\epsilon_{ij}\), so each operating host faces logit demand out of \(M(m)\) travelers. Host \(i\) produces nights at constant marginal cost
\[
c_i=x_i^{c\prime}\lambda+\zeta_i
\]
up to the type-specific capacity \(K_{m,k}\), beyond which production is infeasible, and chooses its operating type as
\[
k_i^*=\arg\max_{k\in\{M,H,O\}}
\left\{
\overline{\pi}_{i,k}\!\left(p_{i,k}^*(A(m));A(m)\right)-x_i^{e\prime}\gamma_k+\sigma\nu_{i,k}
\right\},
\]
where \(\overline{\pi}_{i,k}\) is the post-entry profit at the optimal price \(p_{i,k}^*(A(m))\), the payoff from non-participation consists of the shock \(\sigma\nu_{i,O}\) alone, and \(\nu_{i,k}\) are iid Type-I Extreme Value entry shocks. Relative to Section~\ref{sec:estimation}, which normalizes the entry-shock scale to one and estimates the profit coefficient \(\rho\), the simulation adopts the reciprocal normalization that fixes the profit coefficient to one and estimates the shock scale \(\sigma\).

\paragraph{Parameter Setting.}
Each economy consists of \(20\) markets with \(160\) potential hosts each, or \(3{,}200\) hosts in total, with \(M(m)=500\); the covariates \(x_i^d\), \(x_i^c\), and \(x_i^e\) are independent standard normal draws, with an intercept included in \(x_i^c\) and \(x_i^e\). The true parameters are \(\alpha=1.20\), \(\beta=0.60\), \(\lambda=(1.30,\,-0.30)\), \(\gamma_M=(0.00,\,0.60)\), \(\gamma_H=(0.70,\,0.30)\), and \(\sigma=0.80\). The demand and cost shocks \((\xi_i,\zeta_i)\) are mean-zero Gaussian with standard deviations \(0.50\) and \(0.40\) and correlation \(\rho_{\xi\zeta}\). Hotel capacity is \(K_H=20\) nights and the night cap for Minpaku operation is \(K_M=10\), so the cap-to-capacity ratio of one half mirrors the statutory 180-night limit relative to the calendar year. We consider two designs that differ only in the shock correlation: a baseline with \(\rho_{\xi\zeta}=0\) and an endogeneity design with \(\rho_{\xi\zeta}=0.8\), under which price is correlated with the demand shock \(\xi_i\); the two designs therefore isolate the role of price endogeneity while holding every other feature of the environment fixed.

\paragraph{How to Solve.}
We solve each simulated market separately. In the pre-reform regime, hosts face no capacity constraint. Because the unconstrained optimal price \(c_i+1/\alpha\) does not depend on market conditions, the aggregator
\[
A(m)=1+\sum_{i'\in\overline{\mathcal I}(m)}\exp\!\left(-\alpha p_{i'}+x_{i'}^{d\prime}\beta+\xi_{i'}\right)
\]
is obtained directly by evaluating this sum at those prices.

The post-reform equilibrium requires a fixed-point calculation because type choices and cap-constrained prices depend on the aggregator, which in turn sums over the resulting choices. We solve this fixed point by damped iteration. Given a current value of \(A(m)\), every host computes the optimal price under each type---the unconstrained price \(c_i+1/\alpha\) when implied quantity is below the relevant capacity and otherwise the price at which residual demand equals that capacity---and selects the type with the highest entry payoff. Summing the implied demand contributions yields an updated aggregator \(A^{new}(m)\). Starting from the pre-reform value, we update \(A(m)\leftarrow\tfrac{1}{2}A^{new}(m)+\tfrac{1}{2}A(m)\) until the relative change falls below \(10^{-10}\), allowing up to \(10{,}000\) iterations.

The damped iteration converges in more than \(90\) percent of market--replication pairs. In the remaining cases, some host is nearly indifferent between two types at the candidate aggregator. Because the type choice is discrete, that host's entry decision moves \(A(m)\) enough to reverse its own ranking, and the iteration cycles between allocations that differ in the choices of one or a few marginal hosts. The resulting oscillation remains within a band of at most \(2.7\) percent of the aggregator, with a median band of \(0.6\) percent, and we use the final iterate in those cases.

For each design, we draw \(100\) independent replications of covariates and shocks and generate pre- and post-reform data at the solved equilibria. We then apply the three-stage procedure exactly as in the empirical application: two-stage least squares for the demand moments, a regression of implied marginal costs on the cost shifters, and maximum likelihood for the type-choice model using recovered profits.

\subsection{Simulation of Bunching Patterns}\label{sec:mc_bunching}

The clearest fingerprint of the night cap in the data is the concentration of Minpaku activity just at the 180-night limit, documented in Figure~\ref{fg:annual_nights_stayed_distribution}, and a model used to evaluate cap counterfactuals should generate this concentration endogenously---and predict how it moves as the cap changes---rather than assume it.

\begin{figure}[!ht]
  \begin{center}
      \includegraphics[width=\textwidth]{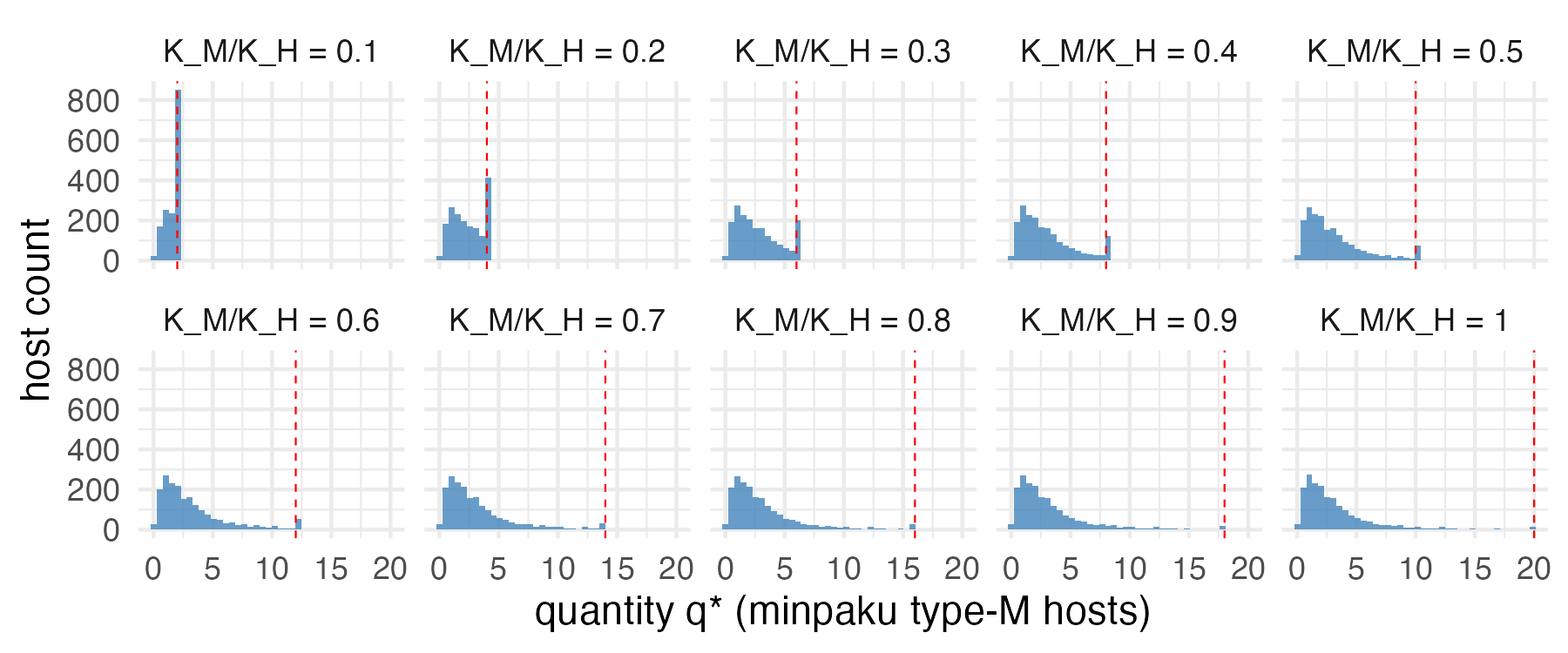}
      \caption{Comparative Statics of the Minpaku Quantity Distribution with Respect to the Night Cap}
      \label{fg:mc_bunching_K_M_sweep}
  \end{center}
  \footnotesize \textit{Notes}: Each panel plots the histogram of equilibrium nights among hosts choosing Minpaku operation, pooled across the \(20\) markets of one baseline-design replication, for the cap ratio \(K_M/K_H\) indicated in the panel title. The dashed vertical line marks the night cap \(K_M\). Hotel capacity is fixed at \(K_H=20\).
\end{figure}

Figure~\ref{fg:mc_bunching_K_M_sweep} performs this check in the baseline design. Holding one realization of covariates and shocks fixed, we vary the cap ratio \(K_M/K_H\) from \(0.1\) to \(1.0\) in steps of \(0.1\), re-solve the post-reform equilibrium in every market, and plot the distribution of equilibrium nights among hosts who choose Minpaku operation, with the dashed line marking the cap. At every ratio a mass of constrained hosts locates exactly at \(K_M\): these hosts would sell more nights at their unconstrained price, so they instead raise price until residual demand equals the cap, and the interior part of the distribution consists of hosts whose unconstrained quantity falls below the cap. As the cap loosens, the point mass travels rightward and shrinks relative to the interior mass, since fewer hosts remain constrained at a higher \(K_M\). The model thus reproduces the empirical concentration at the statutory limit through the pricing response of capped hosts rather than through rationing, and it delivers the comparative static that motivates the counterfactual analysis: tightening the cap thickens the constrained mass at the kink.

\subsection{Monte Carlo Simulation Results}\label{sec:mc_results}

Table~\ref{tab:mc_bias_rmse} reports the mean bias and the root mean squared error of each parameter across the \(100\) replications for the baseline and endogeneity designs within the reported parameter configuration. The additional parameter configurations described above produce qualitatively similar patterns of bias and root mean squared error. The first two stages recover the demand and cost parameters essentially without bias in both designs: no absolute bias exceeds \(0.0009\) and no root mean squared error exceeds \(0.0094\). In particular, the price coefficient \(\alpha\) is recovered with bias \(0.0002\) when \(\rho_{\xi\zeta}=0.8\), confirming that the cost shifters purge the price endogeneity generated by correlated demand and cost shocks. The third-stage entry parameters are estimated less precisely because they inherit sampling error from the recovered profits and the equilibrium aggregator: their absolute biases remain no larger than \(0.0067\), and the largest root mean squared error is \(0.1063\), for the Minpaku entry-cost intercept in the endogeneity design. Across all nine parameters and both designs, the three-stage procedure recovers the data-generating values with negligible bias, which supports the estimation strategy used in the empirical analysis.

\begin{table}[H]
  \begin{center}
  \caption{Monte Carlo Bias and RMSE of the Three-Stage Estimator}
  \label{tab:mc_bias_rmse}
  
\begin{tabular}{lrrrrr}
\toprule
\multicolumn{2}{c}{ } & \multicolumn{2}{c}{$\rho_{\xi\zeta} = 0$} & \multicolumn{2}{c}{$\rho_{\xi\zeta} = 0.8$} \\
\cmidrule(l{3pt}r{3pt}){3-4} \cmidrule(l{3pt}r{3pt}){5-6}
Parameter & True & Bias  & RMSE  & Bias & RMSE\\
\midrule
$\alpha$ & 1.2 & -0.0004 & 0.0040 & 0.0002 & 0.0042\\
$\beta_{d}$ & 0.6 & -0.0008 & 0.0094 & 0.0004 & 0.0084\\
\midrule
$\lambda_{c,1}$ & 1.3 & 0.0003 & 0.0081 & 0.0009 & 0.0052\\
$\lambda_{c,2}$ & -0.3 & 0.0009 & 0.0067 & 0.0006 & 0.0071\\
\midrule
$\gamma_{M,1}$ & 0.0 & 0.0016 & 0.0876 & -0.0036 & 0.1063\\
$\gamma_{M,2}$ & 0.6 & 0.0066 & 0.0609 & 0.0009 & 0.0728\\
$\gamma_{H,1}$ & 0.7 & -0.0030 & 0.0647 & -0.0057 & 0.0745\\
$\gamma_{H,2}$ & 0.3 & 0.0067 & 0.0545 & 0.0061 & 0.0637\\
$\sigma$ & 0.8 & -0.0028 & 0.0532 & -0.0013 & 0.0544\\
\bottomrule
\end{tabular}
   \end{center}
  \footnotesize \textit{Notes}: The table reports, for each parameter, the mean bias and the root mean squared error (RMSE) across \(100\) Monte Carlo replications under the baseline design (\(\rho_{\xi\zeta}=0\)) and the endogeneity design (\(\rho_{\xi\zeta}=0.8\)); the two designs are otherwise identical. Horizontal rules separate the three estimation stages: demand, marginal cost, and type choice.
\end{table}

\clearpage
\end{CJK*}
\end{document}